\documentclass[journal]{IEEEtran}
\usepackage{cite}
\usepackage{amsmath,amssymb,amsfonts,amsthm}
\usepackage{graphicx}
\usepackage{multirow}
\usepackage{subcaption}

\usepackage[labelformat=simple]{subcaption} % Modify
\usepackage[hidelinks]{hyperref}
\usepackage{cleveref}
\crefformat{subfigure}{#2Fig.~#1#3}
\usepackage{colortbl}
\usepackage{textcomp}
\usepackage{enumerate,paralist}
\usepackage{mathrsfs} 
\usepackage{setspace}
\usepackage{nomencl}
\usepackage{algpseudocode,algorithm}
\usepackage{threeparttable}
\usepackage{booktabs}
\usepackage{multirow}
\usepackage{array}
\usepackage{placeins}
\makenomenclature

\theoremstyle{definition}

\newtheorem{remark}{\bf Remark}

\theoremstyle{definition}
\newtheorem{definition}{Definition}

\graphicspath{{Graphics/}}

\begin{document}
	\title{Decoupled Multi-Kernel Correntropy-Based Invariant Extended Kalman Filter for IMUs}
	\author{Yichen Liang, Shilei Li, Lisheng Kuang, Chongyi Zhong, Dawei Shi, Ling Shi
		\thanks{Yichen Liang, Shilei Li, Dawei Shi, and Chongyi Zhong are with the School of Automation, Beijing Institute of Technology, China (e-mail: 3120250910@bit.edu.cn, shileili@bit.edu.cn, chongyizhong@bit.edu.cn, daweishi@bit.edu.cn).}
        \thanks{Lisheng Kuang is with The BioRobotics Institute, Scuola Superiore
Sant’Anna, 56025 Pisa, Italy (e-mail: kuanglisheng@gmail.com).}
\thanks{Ling Shi is with the Department of Electronic and Computer Engineering
and with the Department of Chemical and Biological Engineering, The Hong
Kong University of Science and Technology, Hong Kong, China (e-mail:
eesling@ust.hk).}
}
        
\maketitle
\begin{abstract}
Inertial Measurement Units (IMUs) are widely utilized in state estimation applications. However, their performance can deteriorate significantly in the presence of unknown disturbances. This paper proposes a Decoupled Multi-Kernel Correntropy-Based Invariant Extended Kalman Filter (DMKCIEKF) for robust IMU orientation estimation. By integrating a multi-kernel correntropy-based filtering mechanism with Lie group theory, the proposed method effectively suppresses disturbances in accelerometer and magnetometer measurements. Moreover, the magnetic vector is projected onto the horizontal plane such that magnetometer measurements contribute exclusively to yaw estimation, while their influence on roll and pitch is eliminated. Combined with a time-separated measurement update scheme, the proposed approach accommodates the rate mismatch between accelerometer and magnetometer measurements. Experiments were conducted to evaluate the orientation estimation performance of the DMKCIEKF under both static and dynamic conditions, with and without magnetic interference. The experimental results demonstrate that the proposed DMKCIEKF consistently outperforms existing estimators in both static and dynamic scenarios. In particular, the root mean square error (RMSE) is kept below $\textbf{0.709}^\circ$ for roll and pitch angles, even under severe magnetic interference.
\end{abstract}

	
	\section{INTRODUCTION}
    Inertial Measurement Units (IMUs) are compact sensors capable of real-time processing, which makes them widely used in various fields such as unmanned systems \cite{10478924}, \cite{bovconStereoObstacleDetection2018}, \cite{shengComprehensiveReviewHumanoid2025}, industrial equipment \cite{10768972}, and human motion estimation \cite{mcgrath2022body}, \cite{hurLearningBasedLower2025}. An IMU typically consists of an accelerometer, a gyroscope, and a magnetometer. Gyroscope measurements provide accurate short-term orientation estimation but suffer from drift over time. To compensate for this drift, IMU-based orientation estimation methods incorporate gravity information from accelerometers and magnetic vector from magnetometers. Existing approaches can be broadly classified into deterministic and probabilistic methods \cite{vitali2020robust}.

Deterministic methods include gradient descent \cite{madgwick2011estimation} and complementary filters \cite{wu2016fast}. Owing to their computational efficiency, these methods are widely adopted in real-time estimation scenarios \cite{fung2018usability, shi2023imu}. Probabilistic methods, in contrast, have been more extensively studied due to their superior performance. Several Kalman filter–based variants have been proposed, including the Extended Kalman Filter (EKF) \cite{duan2020new, yaoTightlyCoupledAdaptive2025,sabatiniEstimatingThreeDimensionalOrientation2011}, the Invariant Extended Kalman Filter (IEKF) \cite{potokar2021invariant, yangDecoupledRightInvariant2022}, the Unscented Kalman Filter (UKF) \cite{guStateTransformationUKF2025}, and the Error-State Kalman Filter (ESKF) \cite{li2021improved}.  
Among these, the IEKF propagates estimation errors on the Lie group manifold, rendering the error dynamics independent of the current state \cite{barrau2016invariant}. This property leads to a linear error system and enhances the reliability and robustness of orientation estimation in nonlinear settings.

Due to the highly variable operational environments of IMUs, external disturbances pose significant challenges to reliable orientation estimation. For accelerometers, disturbances arising from the sensor's free acceleration during motion are difficult to model, adversely affecting orientation correction. Similarly, magnetometers are highly susceptible to external magnetic disturbances, which may result in severely corrupted measurements. 

To address these challenges, numerous studies have proposed strategies to improve the robustness and accuracy of orientation estimation algorithms. Radak \textit{et al.} \cite{radakQGDOEIMUOrientation2025} and Laidig \cite{laidigVQFHighlyAccurate2023} enhanced robustness by operating directly in the quaternion domain and incorporating acceleration filtering and magnetic disturbance suppression. Xiang \textit{et al.} \cite{xiang2017external} modeled external accelerations using a Gaussian–Markov process, enabling robust performance across different filtering frameworks.

Another line of research focuses on decoupling magnetometer measurements from roll and pitch estimation to mitigate magnetic disturbances. Valenti \textit{et al.} \cite{valenti2015linear} decoupled the attitude quaternion using accelerometer and magnetometer data, while Seel \textit{et al.} \cite{seel2017eliminating} enforced linear constraints to prevent magnetic deviations from affecting roll and pitch. Soo  \textit{et al.} \cite{suhQuaternionBasedIndirectKalman2012a} modified magnetic measurements to reduce their influence on inclination estimation, and Rong \textit{et al.} \cite{rongEKFBasedAttitudeEstimator2023} regulated the Kalman gain in an EKF framework to confine magnetic updates to yaw angle. However, under strong magnetic interference or significant non-gravitational accelerations, these methods may still suffer performance degradation, particularly in yaw estimation.

% While the aforementioned methods enhance robustness against disturbances in accelerometer and magnetometer measurements, they typically come at the cost of estimation accuracy under nominal conditions. In environments with strong magnetic interference or significant non-gravitational accelerations, the performance of these methods may degrade substantially—especially in yaw angle estimation.

To improve robustness against disturbances in attitude estimation, the Maximum Correntropy Criterion (MCC) has been introduced and widely applied in machine learning, state estimation, and navigation systems \cite{chen2017maximum,10506990,10526402,liuSINSAidedCorrect2022}. The robustness of MCC arises from the Correntropy Induced Metric (CIM), which adaptively approximates the $\ell_0$, $\ell_1$, or $\ell_2$ norms according to measurement deviations \cite{liu2007correntropy}. Based on this property, Li \textit{et al.} \cite{li2022multi} proposed a Multi-Kernel Maximum Correntropy Kalman Filter for orientation estimation (MKMCKF-OE) under the ESKF framework, where multiple kernels enhance robustness to transient accelerometer and magnetometer disturbances. Subsequently, this techniques is applied to the extended Kalman filter and extended smoother for IMUs~\cite{liMultiKernelCorrentropySmoother2025}.  However, since the effects of the accelerometer and magnetometer measurements on the state are not explicitly decoupled in the filter update, long-term sensor biases or disturbances may still propagate and affect all three attitude axes.

Existing orientation estimation methods may exhibit limitations in theoretical consistency and practical robustness, as summarized in Table~\ref{tab:existing_methods_comparison}. One potential limitation is the insufficient consideration of the inherent Lie group structure of $\mathrm{SO}(3)$, which may affect estimator consistency and result in trajectory-dependent divergence and inaccurate error propagation. Together with practical sensor disturbances, such as motion-induced accelerations in accelerometer measurements and external magnetic interference in magnetometer readings, these factors pose significant challenges for robust orientation estimation. These challenges are further aggravated by asynchronous sensor measurements caused by mismatched sampling rates, leading to additional errors during sensor fusion. Although the Maximum Correntropy Criterion provides a promising mechanism for handling non-Gaussian disturbances, its systematic integration with invariant filtering frameworks remains limited, highlighting a critical gap in the development of robust and consistent orientation estimation methods.

\begin{table}[htbp]
\setlength{\tabcolsep}{4pt}
    \centering
    \caption{Comparison with Existing Methods}
    \begin{tabular}{lcccc}
        \hline
        Method & Robust & Decoupled & Multi-Rate & Lie-Group \\ 
        \hline
        Xiang\cite{xiang2017external}&$\checkmark$ & $\times$ &$\times$&$\times$\\ 
        Valenti\cite{valenti2015linear}&$\times$ & $\checkmark$ &$\times$&$\times$\\ 
         Seel\cite{seel2017eliminating}&$\times$ & $\checkmark$ &$\times$&$\times$\\ 
         Li\cite{li2021multi}&$\checkmark$ & $\times$ &$\times$&$\times$\\ 
         Our Method&$\checkmark$ & $\checkmark$ &$\checkmark$&$\checkmark$\\ 
         \hline
    \end{tabular}
    \label{tab:existing_methods_comparison}
\end{table}
\setlength{\tabcolsep}{6pt}
To address the above challenges, we propose the DMKCIEKF for orientation estimation of IMUs. The proposed approach integrates three key components: an IEKF framework that preserves geometric consistency on $\mathrm{SO}(3)$, a multi-kernel correntropy mechanism to enhance robustness against non-Gaussian disturbances, and a decoupling strategy that confines magnetic interference to the yaw angle. As a unified framework, the proposed method enables accurate orientation estimation under severe magnetic disturbances and dynamic motion conditions. The effectiveness of the DMKCIEKF-OE is validated through both static and dynamic experiments and is compared against several state-of-the-art algorithms. The source code is publicly available at \href{https://github.com/State-Estimation/DMKCIEKF-OE}{\underline{\textit{DMKCIEKF GitHub repository}}}
.  The main contributions of this work are summarized as follows:
\begin{enumerate}
    \item An IEKF-based orientation estimation algorithm is developed, which preserves estimator consistency on $\mathrm{SO}(3)$ while effectively suppressing magnetic interference in IMU measurements.
    \item A decoupled, time-separated measurement update scheme is introduced to accommodate multi-rate sensor measurements and isolate magnetic disturbances, ensuring that roll and pitch estimation remains unaffected by magnetometer noise.
    \item The proposed algorithm is systematically evaluated through static and dynamic gait experiments, demonstrating consistently superior orientation estimation accuracy compared with multiple state-of-the-art methods.
\end{enumerate}

    This paper is structured as follows. The necessary preliminaries are provided in Section II. Our proposed method is detailed in Section III. The static and dynamic experiments of IMUs are presented in Section IV. The conclusion is drawn in Section~V.

\begin{figure}[t]
\centering
\includegraphics[width=\linewidth]{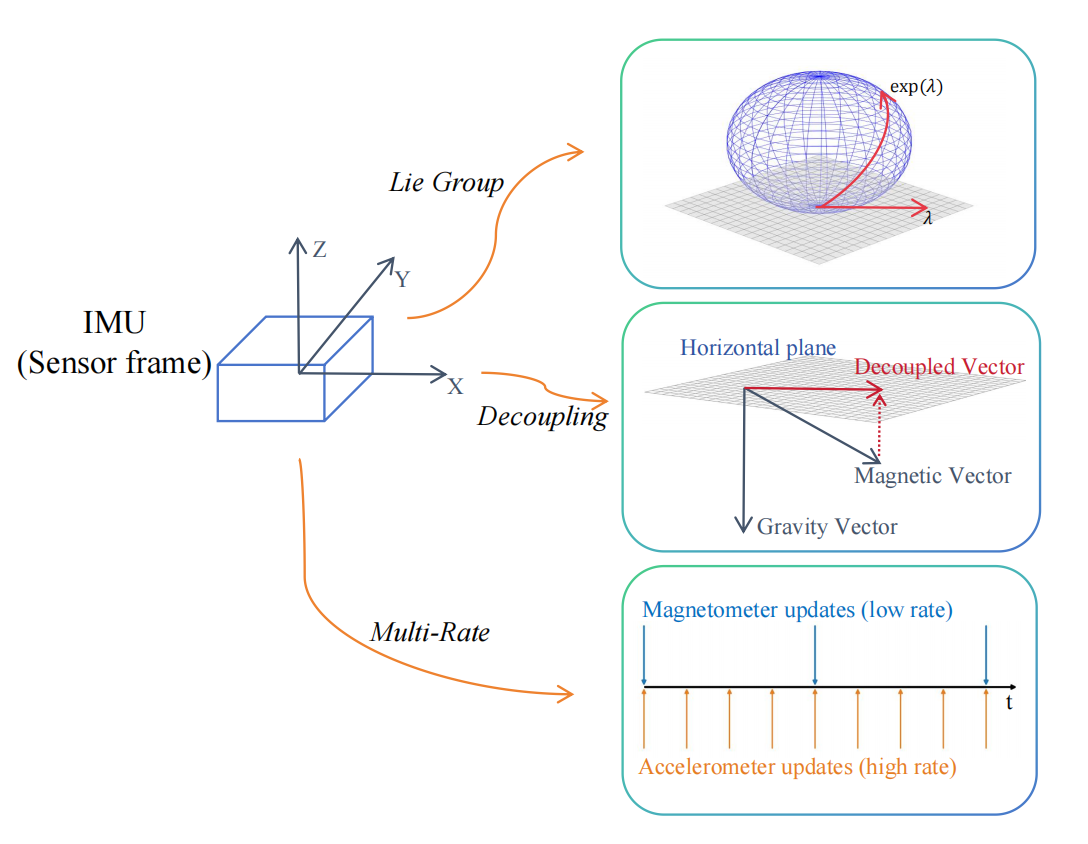}
\caption{
Framework of the proposed method.
The state is modeled on the Lie group for rotation representation.
A decoupling strategy projects the magnetic vector onto the horizontal plane to reduce disturbances.
A multi-rate scheme fuses high-rate accelerometer and low-rate magnetometer updates.
}
\label{fig:framework}
\end{figure}

\section{PRELIMINARIES}
In this section, we first introduce the IMU model and the theoretical foundation of multi-kernel correntropy. Then, we present the IEKF for IMU-based attitude estimation.

\subsection{IMU Model}
The gyroscope measures angular velocity, while the accelerometer and magnetometer measure three-axis linear acceleration and magnetic field vectors, respectively. The measurement model can be expressed as
\begin{align}
    \hat{\omega}_t &= \omega_t + \mathbf{w}_t^{\omega},  \label{IMUo}\\
    \hat{\mathbf{a}}_t &= \mathbf{a}_g + d_t^a + \mathbf{w}_t^{a}, \label{IMUa}\\
    \hat{\mathbf{m}}_t &= \mathbf{m}_t + d_t^m + \mathbf{w}_t^{m},  \label{IMUm}
\end{align}
where $\hat{\omega}_t$, $\hat{\mathbf{a}}_t$, and $\hat{\mathbf{m}}_t$ denote the measured angular velocity, acceleration, and magnetic field vector, respectively; $\omega_t$, $\mathbf{a}_g$, and $\mathbf{m}_t$ are the corresponding true signals, with $\mathbf{a}_g$ representing the gravitational acceleration expressed in the sensor frame. The terms $d_t^a$ and $d_t^m$ denote external disturbances acting on the accelerometer and magnetometer, respectively, and $\mathbf{w}_t^\omega$, $\mathbf{w}_t^a$, and $\mathbf{w}_t^m$ represent additive Gaussian white measurement noise for each sensor.

For sensor data fusion, we adopt the North-East-Down (NED) coordinate system as the reference frame (denoted as the $\varepsilon$-frame). The IMU sensor frame (denoted as the $s$-frame) is defined such that its $x_s$-axis aligns with the roll axis, the $y_s$-axis aligns with the pitch axis, and the $z_s$-axis aligns with the yaw axis of the IMU.

The normalized reference vectors for the accelerometer and magnetometer in the reference frame are expressed as \cite{madgwick2011estimation}
\begin{equation}
    \boldsymbol{r}_{a}^\varepsilon = \begin{bmatrix} 0 & 0 & 1 \end{bmatrix}^\top, \quad
    \boldsymbol{r}_{m}^\varepsilon = \begin{bmatrix} 1 & 0 & 0 \end{bmatrix}^\top, 
    \label{refVec}
\end{equation}
where the accelerometer reference vector is normalized to represent unit gravity, and the magnetometer reference vector contains only the north component.

\subsection{Multi-kernel Correntropy}

Correntropy is an information-theoretic measure for quantifying local similarity between random variables and has been widely adopted in robust estimation under non-Gaussian noise. Let $X = [x_1, \ldots, x_p]^\top$ and $Y = [y_1, \ldots, y_p]^\top$ be two $p$-dimensional random vectors. The vector correntropy is defined as the sum of element-wise correntropies:
\begin{equation}
\mathcal{C}(X,Y)
= \sum_{i=1}^{p} \mathbb{E}\!\left[G_{\sigma_i}(x_i,y_i)\right],
\label{eq:vector_correntropy_def}
\end{equation}
where the Gaussian kernel is given by
\begin{equation}
G_{\sigma_i}(x_i,y_i)
= \sigma_i^{2}\exp\!\left(-\frac{e_i^{2}}{2\sigma_i^{2}}\right),
\label{eq:gaussian_kernel_vector}
\end{equation}
with $\sigma_i>0$ denoting the kernel bandwidth of the $i$-th component and $e_i = x_i - y_i$ being the corresponding error.

The bandwidth vector $\sigma = [\sigma_1, \sigma_2, \ldots, \sigma_p]^{\top}$
controls the local similarity scale, enabling the correntropy measure to adapt to heterogeneous noise characteristics across vector components. This multi-kernel formulation is particularly suitable for multi-dimensional estimation problems in which different components may be affected by distinct non-Gaussian noise characteristics.
\subsection{Invariant Extended Kalman Filter}

\subsubsection{State representation}
In human pose estimation using inertial sensors, 3-D limb orientations are modeled on the Lie group $\mathcal{G} = \mathrm{SO}(3)$, with the associated Lie algebra denoted as $\mathfrak{g} = \mathfrak{so}(3)$. The hat operator $(\cdot)^\wedge : \mathbb{R}^{\dim \mathfrak{g}} \rightarrow \mathfrak{g}$ provides a linear mapping from the tangent space at the identity to the Lie algebra, which enables the definition of the exponential map
\begin{equation}
    \exp(\cdot) : \mathbb{R}^{\dim \mathfrak{g}} \rightarrow \mathcal{G}.
\end{equation}

The state of the estimator is defined as
\begin{equation}
    \mathbf{X}_t \triangleq \mathbf{R}_t \in \mathrm{SO}(3).
\end{equation}

For any $\xi \in \mathbb{R}^{\dim \mathfrak{g}}$, the hat operator yields the corresponding skew-symmetric matrix representation,
\begin{equation}
    \xi^\wedge = \xi_\times,
\end{equation}
where $(\cdot)_\times$ denotes the skew-symmetric matrix operator defined as
\begin{equation}
    \left(
    \begin{bmatrix}
        a \\ b \\ c
    \end{bmatrix}
    \right)_\times
    =
    \begin{bmatrix}
        0 & -c & b \\
        c & 0 & -a \\
        -b & a & 0
    \end{bmatrix}.
\end{equation}

\subsubsection{Measurement model}
The IEKF framework requires the measurement model to be left- or right-invariant, such that both the errors and innovations preserve this invariant property. Considering the system state $\mathbf{X}_t \in \mathcal{G}$, the measurement model can be defined as follows.

\begin{definition}[Invariant error~\cite{barrau2016invariant}]
The right- and left-invariant errors between two states $\mathbf{X}_t \in \mathcal{G}$ and $\check{\mathbf{X}}_t \in \mathcal{G}$ are defined as
\begin{equation}
    \eta^R_t = \check{\mathbf{X}}_t \mathbf{X}_t^{-1},
\end{equation}
\begin{equation}
    \eta^L_t = \mathbf{X}_t^{-1} \check{\mathbf{X}}_t.
\end{equation}
\end{definition}

\begin{definition}[Invariant observation~\cite{barrau2016invariant}]
The right- and left-invariant observations are defined as
\begin{equation}
    \check{\mathbf{z}}^R_t = \check{\mathbf{X}}_t^{-1} b + \mathbf{w}_t, \label{zR}
\end{equation}
\begin{equation}
    \check{\mathbf{z}}^L_t = \check{\mathbf{X}}_t b + \mathbf{w}_t,
\end{equation}
where $\check{\mathbf{X}}_t$ is the estimated state, and $b$ is a constant vector expressed in the global frame. Both left- and right-invariant observation models describe the same physical sensor measurement of the vector $b$, but under different group actions. Therefore, the same measurement noise $\mathbf{w}_t \sim \mathcal{N}(0,\mathbf{R})$ is used in both cases.
\end{definition}

Accordingly, the right- and left-invariant innovation terms based on multi-channel measurements are defined as
\begin{equation}
    \mathbf{v}^R_t =
    \begin{bmatrix}
        \check{\mathbf{X}}_t(\mathbf{z}^{R,1}_t - \check{\mathbf{z}}^{R,1}_t) \\
        \check{\mathbf{X}}_t(\mathbf{z}^{R,2}_t - \check{\mathbf{z}}^{R,2}_t) \\
        \vdots \\
        \check{\mathbf{X}}_t(\mathbf{z}^{R,N}_t - \check{\mathbf{z}}^{R,N}_t)
    \end{bmatrix},
    \label{innovation}
\end{equation}
\begin{equation}
    \mathbf{v}^L_t =
    \begin{bmatrix}
        \check{\mathbf{X}}_t^{-1}(\mathbf{z}^{L,1}_t - \check{\mathbf{z}}^{L,1}_t) \\
        \check{\mathbf{X}}_t^{-1}(\mathbf{z}^{L,2}_t - \check{\mathbf{z}}^{L,2}_t) \\
        \vdots \\
        \check{\mathbf{X}}_t^{-1}(\mathbf{z}^{L,N}_t - \check{\mathbf{z}}^{L,N}_t)
    \end{bmatrix},
\end{equation}
where $\check{\mathbf{X}}_t$ denotes the estimated state, $\mathbf{z}^{(\cdot),i}_t$ represents the $i$-th measurement, and $\check{\mathbf{z}}^{(\cdot),i}_t$ is the corresponding invariant observation predicted by $\check{\mathbf{X}}_t$.

For clarity, we first derive the observation model for a single measurement channel indexed by $i$. Using the first-order error approximation $\eta_t = \exp(\xi_t^\wedge) \approx \mathbf{I} + \xi_t^\wedge$, the right-invariant innovation of the $i$-th channel can be written as
\begin{align}
    \mathbf{v}^{R,i}_t
    &= \check{\mathbf{X}}_t(\mathbf{z}^{R,i}_t - \check{\mathbf{z}}^{R,i}_t) \nonumber \\
    &= \check{\mathbf{X}}_t(\mathbf{X}_t^{-1} b_i + \mathbf{w}_{i,t} - \check{\mathbf{X}}_t^{-1} b_i) \nonumber \\
    &= \eta^{R,i}_t b_i + \check{\mathbf{X}}_t \mathbf{w}_{i,t} - b_i \\
    &\approx (\mathbf{I} + {\xi_t^R}^\wedge) b_i + \check{\mathbf{X}}_t \mathbf{w}_{i,t} - b_i \nonumber \\
    &= {\xi_t^R}^\wedge b_i + \check{\mathbf{X}}_t \mathbf{w}_{i,t} \nonumber \\
    &\triangleq \mathbf{H}_{t}^{i} \xi_t^R + \check{\mathbf{X}}_t \mathbf{w}_{i,t}. \nonumber
\end{align}

By stacking all $N$ measurement channels, the overall observation model can be compactly written as
\begin{equation}
    \mathbf{v}^R_t =
    \begin{bmatrix}
        \mathbf{v}^{R,1}_t \\
        \mathbf{v}^{R,2}_t \\
        \vdots \\
        \mathbf{v}^{R,N}_t
    \end{bmatrix}
    =
    \begin{bmatrix}
        \mathbf{H}_t^1 \\
        \mathbf{H}_t^2 \\
        \vdots \\
        \mathbf{H}_t^N
    \end{bmatrix}
    \xi_t^R
    +
    \begin{bmatrix}
        \check{\mathbf{X}}_t \mathbf{w}_{1,t} \\
        \check{\mathbf{X}}_t \mathbf{w}_{2,t} \\
        \vdots \\
        \check{\mathbf{X}}_t \mathbf{w}_{N,t}
    \end{bmatrix}
    \triangleq \mathbf{H}_t \xi_t^R + \mathbf{W}_t.
    \label{eq:observation}
\end{equation}

\section{PROPOSED METHOD}
This section derives the DMKCIEKF-OE based on the IMU model. The proposed approach enhances robustness against diverse noise disturbances through a multi-kernel correntropy framework and mitigates magnetic interference by decoupling magnetometer measurements, thereby restricting their influence to yaw estimation.

\subsection{Multi-kernel Correntropy-based Right-Invariant EKF}

This subsection introduces the right-invariant Kalman filter based on multi-kernel correntropy, which serves as the main filtering framework of this work. The detailed derivation of the proposed MKCRIEKF-OE is presented as follows.

According to the reference vectors for the accelerometer and magnetometer in (\ref{refVec}), the right-invariant innovation (\ref{innovation}) can be obtained from the accelerometer and magnetometer measurements as
\begin{equation}
    \mathbf{v}_t^R =
    \begin{bmatrix}
        \check{\mathbf{X}}_t \left(
        \hat{\mathbf{a}}_t 
        - \check{\mathbf{X}}_t^{-1} 
        \boldsymbol{r}_{a}^\varepsilon 
        \right) \\
        \check{\mathbf{X}}_t \left(
        \hat{\mathbf{m}}_t
        - \check{\mathbf{X}}_t^{-1} 
        \boldsymbol{r}_{m}^\varepsilon
        \right)
    \end{bmatrix}.
\end{equation}

By substituting the right-invariant innovation~(\ref{innovation}) into the measurement equation~(\ref{eq:observation}), the observation matrix $\mathbf{H}_t$ is obtained. This leads to the following linearized observation dynamics:
\begin{equation}
\small
    \begin{bmatrix}
        0 \\
        \mathbf{v}^R_t
    \end{bmatrix}
    =
    \begin{bmatrix}
        \mathbf{I} \\
        \mathbf{H}_t
    \end{bmatrix}
    \xi_{t}
    +
    \nu_t,
    \label{eq:model}
\end{equation}
where the noise term $\nu_t$ is given by
\begin{equation*}
    \nu_t =
    \begin{bmatrix}
        -\xi_{t} \\
        \check{\mathbf{X}}_{t}\mathbf{w}_t
    \end{bmatrix}.
\end{equation*}

Then, the covariance of the noise term is derived as
\begin{equation}
\small
\begin{split}
    \mathbb{E}[\nu_t \nu_t^\top]
    &=
    \begin{bmatrix}
        \check{\mathbf{P}}_{t} & 0 \\
        0 & \check{\mathbf{X}}_{t} \mathbf{w}_t \mathbf{w}_t^\top (\check{\mathbf{X}}^{-1}_{t})^\top
    \end{bmatrix} \\
    &=
    \begin{bmatrix}
        \check{\mathbf{P}}_{t} & 0 \\
        0 & \check{\mathbf{X}}^{-1}_{t} \mathbf{R} (\check{\mathbf{X}}^{-1}_{t})^\top
    \end{bmatrix} \\
    &=
    \begin{bmatrix}
        \mathbf{B}_{p}\mathbf{B}^\top_{p} & 0 \\
        0 & \mathbf{B}_r\mathbf{B}^\top_r
    \end{bmatrix}
    \triangleq \mathbf{B}_t\mathbf{B}^\top_t,
\end{split}
\label{eq:Covnu}
\end{equation}
where $\mathbf{B}_t$ is obtained via the Cholesky decomposition of $\mathbb{E}[\nu_t \nu_t^\top]$.

Left-multiplying both sides of (\ref{eq:model}) by $\mathbf{B}_t^{-1}$ yields
\begin{equation}
\small
    \mathbf{d}_t = \mathbf{W}_t \xi_{t} + e_t,
    \label{eq:Dt}
\end{equation}
with
\[
\mathbf{d}_t=\mathbf{B}^{-1}_t
\begin{bmatrix}
0\\
\mathbf{v}^R_t
\end{bmatrix}, \quad
\mathbf{W}_t=\mathbf{B}^{-1}_t
\begin{bmatrix}
\mathbf{I}\\
\mathbf{H}_t
\end{bmatrix}, \quad
e_t=\mathbf{B}^{-1}_t \nu_t.
\]

To enhance robustness in IMU orientation estimation, a multi-kernel correntropy-based cost function $J(\xi_t)$ is introduced:
\begin{equation}
\small
    J(\xi_t)
    =
    \sum^l_{i=1} G_{\sigma_i}(e_i)
    =
    \sum^l_{i=1} \sigma_i^2
    \exp\left(
        -\frac{(d_{t,i} - w_{t,i} \xi_t)^2}{2\sigma_i^2}
    \right),
\end{equation}
where the scalar $d_{t,i}$ and the row vector $w_{t,i}$ denote the $i$-th element of $\mathbf{d}_t$ and the $i$-th row of $\mathbf{W}_t$, respectively. Accordingly, the estimation error is defined as $e_{t,i} = d_{t,i} - w_{t,i} \xi_t$.

The problem is then transformed into an optimization task of finding the optimal $\xi_t$ that maximizes $J(\xi_t)$. The optimal solution satisfies
\begin{equation}
    \frac{\partial J(\xi_t)}{\partial \xi_t}
    =
    \sum^l_{i=1}
    G_{\sigma_i}(e_i)
    w_{t,i}^\top
    (d_{t,i} - w_{t,i}\xi_t)
    = 0.
\end{equation}

The solution can be obtained via a fixed-point iteration by repeatedly applying
\begin{equation}
\small
\begin{split}
    \xi_t^{(j+1)}
    =
    &
    \left(
    \sum^l_{i=1}
    \exp \left(
        -\frac{(e_{t,i}^{(j)})^2}{2\sigma^2_i}
    \right)
    w_{t,i}^\top w_{t,i}
    \right)^{-1}
    \\
    &\times
    \left(
    \sum^l_{i=1}
    \exp \left(
        -\frac{(e_{t,i}^{(j)})^2}{2\sigma^2_i}
    \right)
    w_{t,i}^\top d_{t,i}
    \right),
\end{split}
\label{eq:iteration}
\end{equation}
where the superscript $(j)$ denotes the $j$-th iteration.

This expression can be equivalently rewritten in matrix form as
\begin{equation}
    \xi_t^{(j+1)}
    =
    (\mathbf{W}_t^\top \mathbf{C}_t^{(j)} \mathbf{W}_t)^{-1}
    \mathbf{W}_t^\top \mathbf{C}_t^{(j)} \mathbf{d}_t,
    \label{eq:xi}
\end{equation}
where
\begin{equation}
    \mathbf{C}_t^{(j)} =
    \begin{bmatrix}
        \mathbf{C}_p^{(j)} & 0 \\
        0 & \mathbf{C}_{r}^{(j)}
    \end{bmatrix},
\end{equation}
with
{\footnotesize\begin{align*}
    \mathbf{C}_p^{(j)}
    &=
    \mathrm{diag}
    \left(
        \exp\left(-\frac{(e_{t,1}^{(j)})^2}{2\sigma_1^2}\right),
        \ldots,
        \exp\left(-\frac{(e_{t,n}^{(j)})^2}{2\sigma_n^2}\right)
    \right), \\
    \mathbf{C}_r^{(j)}
    &=
    \mathrm{diag}
    \left(
        \exp\left(-\frac{(e_{t,n+1}^{(j)})^2}{2\sigma_{n+1}^2}\right),
        \ldots,
        \exp\left(-\frac{(e_{t,n+m}^{(j)})^2}{2\sigma_{n+m}^2}\right)
    \right).
\end{align*}}
Accordingly, the weighted covariance matrices, innovation covariance matrix, and Kalman gain at the $j$-th iteration can be written as
\begin{align}
     \mathbf{K}^{(j)}_t&=\mathbf{P}^{(j)}_t\mathbf{H}_t^\top( \mathbf{S}_t^{(j)})^{-1},\\
     \mathbf{S}_t^{(j)}&=\mathbf{H}_t \mathbf{P}^{(j)} _t\mathbf{H}_t^\top + \mathbf{R}^{(j)}_t, \\
     \mathbf{P}^{(j)}_t &=\mathbf{B}_p (\mathbf{C}_p^{(j)})^{-1} \mathbf{B}^\top_{p},\\
     \mathbf{R}^{(j)}_t &=\mathbf{B}_r (\mathbf{C}_r^{(j)})^{-1} \mathbf{B}^\top_{r}.
\end{align}

 \begin{algorithm}
                \caption{MKCRIEKF-OE}
                \label{MKCIEKF}
                \begin{algorithmic}[1]
                    \item \textbf{Initialization}
                    \item  Choose $\sigma_1,\sigma_2,\dots,\sigma_9$ to span multiple noise scales based on nominal IMU noise statistics, set $m_{iter}$ as the maximum iteration number, and use $\epsilon$ as the convergence threshold;
                    \item \textbf{State Prediction}
                    \item \(\check{\mathbf{X}}_{t} =\hat{\mathbf{X}}_{t-1}\exp (\hat{\omega}_t\Delta t) \)
                    \item \(\check{\mathbf{P}}_{t} =\mathbf{A}_{t} \hat{\mathbf{P}}_{t-1} \mathbf{A}^T_{t}+\mathbf{L}_{t-1}\mathbf{Q}\mathbf{L}^T_{t-1} \)
                    \item Obtain $\mathbf{B}_{p}$ with $\check{\mathbf{P}}_{t}=\mathbf{B}_{p}\mathbf{B}_{p}^\top$
                    \item Obtain $\mathbf{B}_{r}$ with $\check{\mathbf{X}}_{t} \mathbf{R} (\check{\mathbf{X}}_{t})^\top=\mathbf{B}_{r}\mathbf{B}_{r}^\top$
                    \item \textbf{Measurement Update}
                    \item $\mathbf{v}_t^R=\check{\mathbf{X}}_t(\begin{bmatrix}
        \hat{\mathbf{a}}_t \\
        \hat{\mathbf{m}}_t
    \end{bmatrix}-\mathbf{\check{X}}_t^{-1} \begin{bmatrix}
        \boldsymbol{r}_{a}^\varepsilon \\
        \boldsymbol{r}_{m}^\varepsilon
    \end{bmatrix})$
                    \item $\mathbf{X}_{t}^{(0)}=\check{\mathbf{X}}_{t}$
                    \item \textbf{while}\(\frac{\lVert \mathbf{X}_{t}^{(j)}-\mathbf{X}_{t}^{(j-1)}\rVert}{\lVert\mathbf{X}_{t}^{(j-1)}\rVert}>\epsilon\) and \(j\leq m_{iter}\) \textbf{do}
                     \item \(\mathbf{X}_{t}^{(j)}=\exp ((\mathbf{K}_t^{(j)} \mathbf{v}_t^{R})^\wedge)\check{\mathbf{X}}_{t}\)
            \item \(\mathbf{K}^{(j)}_t=\mathbf{P}^{(j)}_t\mathbf{H}_t^\top( \mathbf{S}_t^{(j)})^{-1}\)
            \item \( \mathbf{S}_t^{(j)}=\mathbf{H}_t \mathbf{P}^{(j)} _t\mathbf{H}_t^\top + \mathbf{R}^{(j)}_t\)
            \item \( \mathbf{P}^{(j)}_t =\mathbf{B}_p (\mathbf{C}_p^{j})^{-1} \mathbf{B}^\top_{p}\)
            \item \( \mathbf{R}^{(j)}_t =\mathbf{B}_r (\mathbf{C}_r^{j})^{-1} \mathbf{B}^\top_{r}\)
                    {\footnotesize \item  \( \mathbf{C}_{p}^{(j)}= \mathrm{\small diag}
            \begin{pmatrix}
                \exp(-\frac{(e_{t,1}^{(j)})^2}{2\sigma_1^2}),\exp(-\frac{(e_{t,2}^{(j)})^2}{2\sigma_{2}^2}),\exp(-\frac{(e_{t,3}^{(j)})^2}{2\sigma_3^2})
            \end{pmatrix}\)
                    \item\( \mathbf{C}_{r}^{(j)}=\mathrm{diag}
            \begin{pmatrix}
                \exp(-\frac{(e_{t,4}^{(j)})^2}{2\sigma_{4}^2}),\exp(-\frac{(e_{t,5}^{(j)})^2}{2\sigma_{5}^2}),\ldots,\exp(-\frac{(e_{t,9}^{(j)})^2}{2\sigma_{9}^2})
            \end{pmatrix}\)}
                    \item \( e_{t,i}^{(j)}=d_{t,i}-w_{t,i}\xi_{t}^{(j)}\)
                    \item \(j=j+1\)
                    \item \textbf{end while}
                    \item \(\hat{\mathbf{P}}_{t}=(\mathbf{I}-\hat{\mathbf{K}}_t \mathbf{H}_t)\check{\mathbf{P}}_{t}\)
                \end{algorithmic}
            \end{algorithm} 
        
        Based on the iterative results obtained from the fixed-point method, the posterior state and covariance at time $t$ can be finally derived as
\begin{align}
    \hat{\mathbf{X}}_{t} &= \exp \big((\hat{\mathbf{K}}_t \mathbf{v}_t^R)^\wedge \big)\check{\mathbf{X}}_{t}, \\
    \hat{\mathbf{P}}_{t} &= (\mathbf{I} - \hat{\mathbf{K}}_t \mathbf{H}_t)\check{\mathbf{P}}_{t},
\end{align}
where the Kalman gain $\hat{\mathbf{K}}_t$ is given by the value of $\mathbf{K}^{(j)}_t$ at the final iteration.   The overall algorithmic procedure of MKCRIEKF-OE is summarized in \textbf{Algorithm~\ref{MKCIEKF}}.

In the following, we show that the iteration in \eqref{eq:iteration} admits a unique solution and converges locally under mild conditions.

\begin{remark}[Convergence]
The update rule in \eqref{eq:iteration} can be formulated as a nonlinear fixed-point iteration,
\[
\xi_t^{(j+1)} = f(\xi_t^{(j)}),
\]
where the nonlinearity stems from the correntropy-based exponential reweighting. 
If the initial estimate satisfies $\|\xi_t^{(0)}\| < \gamma$ for some $\gamma > 0$, and the kernel bandwidths $\sigma_i$ are sufficiently large, the induced weights vary smoothly with respect to $\xi_t$. 
Consequently, the mapping $f(\cdot)$ is locally continuously differentiable in a neighborhood of the optimum.

Under these conditions, the Jacobian of $f(\cdot)$ can be bounded as
\begin{equation}
    \|\nabla_\xi f(\xi)\| \le \eta,
\end{equation}
where $\eta \in (0,1)$ depends on the kernel bandwidths. 
This implies that the iteration in \eqref{eq:iteration} is locally contractive.

Therefore, starting from a sufficiently accurate initial value, the sequence $\{\xi_t^{(j)}\}$ converges to a unique fixed point, corresponding to the solution of the underlying nonlinear optimization problem.
\end{remark}

Beyond convergence, we further examine the computational complexity of the proposed algorithm to assess its computational overhead.

\begin{remark}[Computational Complexity]
The computational cost of MKCRIEKF-OE is mainly dominated by the iterative measurement update. 
Let $n$ denote the dimension of the state error. 
In the considered setting with two measurement channels ($l=2$), the dominant operations at each inner iteration are matrix multiplications, covariance updates, and Kalman gain computation, all of which scale as $\mathcal{O}(n^3)$. 
Other steps contribute only lower-order terms.

With a maximum of $m_{\mathrm{iter}}$ inner iterations, the overall complexity per time step is
\begin{equation}
\mathcal{O}_{\mathrm{MKCRIEKF\text{-}OE}} = \mathcal{O}\!\left(m_{\mathrm{iter}}\, n^3\right).
\end{equation}

For comparison, the standard IEKF performs a single linearization and Kalman update per time step, yielding
\begin{equation}
\mathcal{O}_{\mathrm{IEKF}} = \mathcal{O}\!\left(n^3\right).
\end{equation}

Hence, MKCRIEKF-OE introduces an additional factor of $m_{\mathrm{iter}}$ due to the fixed-point iteration, while preserving the same asymptotic complexity order as IEKF. 
Since $m_{\mathrm{iter}}$ is typically small, the resulting overhead remains moderate, enabling improved robustness without a significant increase in computational burden.
\end{remark}

\subsection{Magnetometer Interference Decoupling}
In this work, we propose a decoupling method based on multi-kernel correntropy to address two key challenges. 
First, to handle the disparity between the high-rate accelerometer/gyroscope measurements and the low-rate magnetometer measurements, a multi-rate update mechanism is employed: the accelerometer and gyroscope are sampled at every time instant, while the magnetometer provides measurements once every $k$ intervals ($t = mk$, $k, m \in \mathbb{N}^+$). 
Second, to mitigate magnetic interference in the magnetometer, an accelerometer-assisted decoupling strategy is adopted to confine orientation errors primarily to the yaw angle. 
The resulting multi-rate filtering scheme is formulated as
\begin{equation}
\small
\left\{
\begin{aligned}
&\check{\mathbf{X}}_{t}
=
\hat{\mathbf{X}}_{t-1}
\exp(\hat{\omega}_t \Delta t), \\[6pt]
&\mathbf{v}^R_t =
\left\{
\begin{aligned}
&\mathbf{H}^{\mathrm{acc}}_t \, \xi^R_t
+ \check{\mathbf{X}}_t \, \mathbf{w}^{\mathrm{acc}}_t,
&\qquad \forall\, t > 0, \\[6pt]
&\mathbf{H}^{\mathrm{mag}}_t \, \xi^R_t
+ \check{\mathbf{X}}_t \, \mathbf{w}^{\mathrm{mag}}_t,
&\qquad t = mk .
\end{aligned}
\right.
\end{aligned}
\right.
\end{equation}

We consider the magnetometer data to be synchronous with the gyroscope and accelerometer data. 
To decouple magnetic interference, we eliminate the component of the magnetic vector lying in the gravity reference plane determined by the accelerometer. 
Using $\boldsymbol{r}_{a}^\varepsilon = \begin{bmatrix} 0 & 0 & 1 \end{bmatrix}^\top$, we can compute $\boldsymbol{r}_{a}^s$ as
\begin{equation}
    \begin{bmatrix}
        0 \\ \boldsymbol{r}_{a}^s
    \end{bmatrix}
    =
    (\mathbf{q}_{s,acc}^{\varepsilon})^* \otimes 
    \begin{bmatrix}
        0 \\ \boldsymbol{r}_{a}^{\varepsilon} 
    \end{bmatrix}
    \otimes \mathbf{q}_{s,acc}^{\varepsilon},
\end{equation}
where $\mathbf{q}_{s,acc}^{\varepsilon}$ denotes the state updated by the accelerometer measurement, and $(\cdot)^*$ denotes the quaternion conjugate. 
Using $\boldsymbol{r}_{a}^s$ to project the measured magnetic field vector $\hat{m}_t$ onto the horizontal plane, we obtain
\begin{equation}
    \overline{m}_t
    =
    \hat{m}_t
    -
    (\hat{m}_t \cdot \boldsymbol{r}_{a}^{s})\boldsymbol{r}_{a}^{s}.
\end{equation}

Then, $\overline{m}_t$ is used as the projected magnetic measurement to update the posterior state. 
Accordingly, the right-invariant innovation $\mathbf{v}^R_t$ is reformulated based on the available measurements, accounting for the multi-rate sampling of the sensors:
\begin{equation}
\small
\mathbf{v}^R_t =
\left\{
\begin{aligned}
&\mathbf{v}^{R,\mathrm{acc}}_t
=
\check{\mathbf{X}}_t
(\hat{\mathbf{a}}_t - \check{\mathbf{X}}_t^{-1} \boldsymbol{r}_{a}^\varepsilon),
&& \forall\, t > 0, \\[6pt]
&\mathbf{v}^{R,\mathrm{mag}}_t
=
\check{\mathbf{X}}_t
(\overline{m}_t - \check{\mathbf{X}}_t^{-1} \boldsymbol{r}_{m}^\varepsilon),
&& t = mk.
\end{aligned}
\right.
\label{eq:Vr_multirate}
\end{equation}

The overall algorithm of DMKCIEKF is presented in Algorithm~\ref{DMKCIEKF}.

 \begin{algorithm}
            \caption{DMKCRIEKF-OE}
            \label{DMKCIEKF}
            \begin{algorithmic}[1]
                \item \textbf{Initialization} (same as Algorithm~\ref{MKCIEKF})
                % \item  Define $n=3$ ,$m=3$. Choose $\sigma_1,\sigma_2,\dots,\sigma_{9}$,
                % maximum iteration number $m_{iter}^{acc}$ ,$m_{iter}^{mag}$, and a threshold $\epsilon$;
                \item \textbf{State Prediction} (same as Algorithm~\ref{MKCIEKF})
                % \item \(\check{\mathbf{X}}_{t} =\hat{\mathbf{X}}_{t-1}\exp (\hat{\omega}_t\Delta t) \)
                % \item \(\check{\mathbf{P}}_{t} =\mathbf{A}_{t} \hat{\mathbf{P}}_{t-1} \mathbf{A}^T_{t}+\mathbf{L}_{t-1}\mathbf{Q}_{t-1}\mathbf{L}^T_{t-1} \)
                % \item Obtain $\mathbf{B}_{p}$ with $\check{\mathbf{P}}_{t}=\mathbf{B}_{p}\mathbf{B}_{p}^\top$
                % \item Obtain $\mathbf{B}_{r}$ with $\check{\mathbf{X}}_{t} \mathbf{R} (\check{\mathbf{X}}_{t})^\top=\mathbf{B}_{r}\mathbf{B}_{r}^\top$
                \item \textbf{Accelerometer Update} (for brevity, the iterative procedure is omitted)

                \item $\mathbf{v}^{R,\mathrm{acc}}_t=\check{\mathbf{X}}_t(\hat{\mathbf{a}}_t-\mathbf{\check{X}}_t^{-1} \boldsymbol{r}_{a}^\varepsilon)$
                \item $\mathbf{X}_{t}^{(0)}=\check{\mathbf{X}}_{t}$
        %         \item \textbf{while}\(\frac{\lVert \mathbf{X}_{t}^{(j)}-\mathbf{X}_{t}^{(j-1)}\rVert}{\lVert\mathbf{X}_{t}^{(j-1)}\rVert}>\epsilon\) or \(j\leq m_{iter}^{acc}\) \textbf{do}
        %          \item \(\mathbf{X}_{t}^{(j)}=\exp ((\mathbf{K}_t^{(j)} \mathbf{v}_t^{R})^\wedge)\check{\mathbf{X}}_{t}\)
        % \item \(\mathbf{K}^{(j)}_t=\mathbf{P}^{(j)}_t\mathbf{H}_t^\top( \mathbf{S}_t^{(j)})^{-1}\)
        % \item \( \mathbf{S}_t^{(j)}=\mathbf{H}_t \mathbf{P}^{(j)_t} \mathbf{H}_t^\top + \mathbf{R}^{(j)}_t\)
        % \item \( \mathbf{P}^{(j)}_t =\mathbf{B}_p (\mathbf{C}_p^{j})^{-1} \mathbf{B}^\top_{p}\)
        % \item \( \mathbf{R}^{(j)}_t =\mathbf{B}_r (\mathbf{C}_r^{j})^{-1} \mathbf{B}^\top_{r}\)
        %         \item 
        %         \( \mathbf{C}_{p}^{j}=\mathrm{diag}
        % \begin{pmatrix}
        %     \exp(-\frac{e_{t,1}^{(j)}}{2\sigma_1^2}),\ldots,\exp(-\frac{e_{t,3}^{(j)}}{2\sigma_3^2})
        % \end{pmatrix}\)
        %         \item\(\mathbf{C}_{r}^{j}=\mathrm{diag}
        % \begin{pmatrix}
        %     \exp(-\frac{e_{t,4}^{(j)}}{2\sigma_{4}^2}),\ldots,\exp(-\frac{e_{t,6}^{(j)}}{2\sigma_{6}^2})
        % \end{pmatrix}\)
        %         \item \( e_{t,i}^{(j)}=d_{t,i}-w_{t,i}\xi_{t}^{(j)}\)
        %         \item \(j=j+1\)
        %         \item \textbf{end while}
        
                  \item\(\mathbf{X}_{t}^{acc}=\exp ((\mathbf{K}_t^{acc} \mathbf{v}_t^{R,\mathrm{acc}})^\wedge)\check{\mathbf{X}}_{t}\)
                 \item\(\mathbf{K}_t^{acc}=\mathbf{P}_t(\mathbf{H}_t^{acc})^\top( \mathbf{S}_t)^{-1}\)
                \item \( \mathbf{S}_t=\mathbf{H}_t^{acc} \mathbf{\check{P}}_t \mathbf{H}_t^{acc \top} + \mathbf{R}_t\)
                \item \(\hat{\mathbf{P}}_{t}^{acc}=(\mathbf{I}-\hat{\mathbf{K}}_t^{acc} \mathbf{H}_t^{acc})\check{\mathbf{P}}_{t}\)
                \item \textbf{if the Magnetometer available}
                \item \quad \textbf{Magnetometer Update} 
                \item \quad $\mathbf{v}^{R,\mathrm{mag}}_t=\check{\mathbf{X}}_t(\overline{m}_t-\mathbf{\check{X}}_t^{-1} \boldsymbol{r}_{m}^\varepsilon)$
                % \item \quad $\overline{m}_t=\overline{m}_t/\text{norm}(\overline{m}_t)$,
                % \item \quad \(\mathbf{v}^R_t=\mathbf{H}_t\xi_t^R+\hat{\mathbf{X}}_{t}^{acc}\mathbf{w}_t\)
        %         \item \quad\textbf{while}\(\frac{\lVert \mathbf{X}_{t}^{(j)}-\mathbf{X}_{t}^{(j-1)}\rVert}{\lVert\mathbf{X}_{t}^{(j-1)}\rVert}>\epsilon\) or \(j\leq m_{iter}^{mag}\) \textbf{do}
        %          \item \quad \(\mathbf{X}_{t}^{(j)}=\exp ((\mathbf{K}_t^{(j)} \mathbf{v}_t^{R})^\wedge)\check{\mathbf{X}}_{t}\)
        % \item \quad \(\mathbf{K}^{(j)}_t=\mathbf{P}^{(j)}_t\mathbf{H}_t^\top( \mathbf{S}_t^{(j)})^{-1}\)
        % \item \quad \( \mathbf{S}_t^{(j)}=\mathbf{H}_t \mathbf{P}^{(j)}_t \mathbf{H}_t^\top + \mathbf{R}^{(j)}_t\)
        % \item \quad\( \mathbf{P}^{(j)}_t =\mathbf{B}_p (\mathbf{C}_p^{j})^{-1} \mathbf{B}^\top_{p}\)
        % \item \quad \( \mathbf{R}^{(j)}_t =\mathbf{B}_r (\mathbf{C}_r^{j})^{-1} \mathbf{B}^\top_{r}\)
        %         \item \quad 
        %         \( \mathbf{C}_{p}^{j}=\mathrm{diag}
        % \begin{pmatrix}
        %     \exp(-\frac{e_{t,1}^{(j)}}{2\sigma_1^2}),\exp(-\frac{e_{t,2}^{(j)}}{2\sigma_{2}^2}),\exp(-\frac{e_{t,3}^{(j)}}{2\sigma_3^2})
        % \end{pmatrix}\)
        %         \item \quad\(\mathbf{C}_{r}^{j}=\mathrm{diag}
        % \begin{pmatrix}
        %     \exp(-\frac{e_{t,7}^{(j)}}{2\sigma_{7}^2}),\exp(-\frac{e_{t,8}^{(j)}}{2\sigma_{8}^2}),\exp(-\frac{e_{t,9}^{(j)}}{2\sigma_{9}^2})
        % \end{pmatrix}\)
        %         \item \quad\( e_{t,i}^{(j)}=d_{t,i}-w_{t,i}\xi_{t}^{(j)}\)
        %         \item \quad \(j=j+1\)
        %         \item \quad \textbf{end while}
                \item \quad \(\mathbf{X}_{t}^{mag}=\exp ((\mathbf{K}_t^{mag} \mathbf{v}_t^{R,\mathrm{mag}})^\wedge)\check{\mathbf{X}}_{t}\)
                 \item \quad \(\mathbf{K}_t^{mag}=\mathbf{\hat{P}}^{acc}_t(\mathbf{H}_t^{mag})^\top( \mathbf{S}_t)^{-1}\)
                \item \quad\(\hat{\mathbf{P}}_{t}=(\mathbf{I}-\hat{\mathbf{K}}_t^{mag} \mathbf{H}^{mag}_t)\hat{\mathbf{P}}_{t}^{acc}\)
                \item \quad \( \mathbf{S}_t=\mathbf{H}_t^{mag} \hat{\mathbf{P}}_{t}^{acc} \mathbf{H}_t^{mag \top} + \mathbf{R}_t\)
                \item \quad\(\hat{\mathbf{X}}_{t}=\hat{\mathbf{X}}_{t}^{mag}\)
                \item \textbf{else}
                \item \quad\(\hat{\mathbf{P}}_{t}=\hat{\mathbf{P}}_{t}^{acc}\)
                \item \quad\(\hat{\mathbf{X}}_{t}=\hat{\mathbf{X}}_{t}^{acc}\)
                \item \textbf{end if}
            \end{algorithmic}
        \end{algorithm}

\section{EXPERIMENTS}
To validate the performance of the proposed DMKCIEKF algorithm, a series of static and dynamic orientation estimation experiments were conducted. An Xsens MTi-670 IMU was employed to collect raw sensor data. The gyroscope and accelerometer operated at a sampling rate of 400~Hz, while the magnetometer was sampled at 100~Hz. 

To comprehensively evaluate the advantages of the proposed method, DMKCIEKF was compared with several representative state-of-the-art algorithms, including Gradient Descent (GD) \cite{madgwick2011estimation}, Gradient Descent with Eliminated Magnetic Interference (IGD) \cite{seel2017eliminating}, Extended Kalman Filter (EKF) \cite{sabatiniEstimatingThreeDimensionalOrientation2011}, Invariant Extended Kalman Filter (IEKF) \cite{barrau2016invariant}, Error-State Kalman Filter (ESKF) \cite{vitali2020robust}, Multi-Kernel Maximum Correntropy Kalman Filter (MKMCKF) \cite{liMultiKernelCorrentropySmoother2025}, and the Versatile Quaternion-based Filter (VQF) \cite{laidigVQFHighlyAccurate2023}.The kernel bandwidths were empirically selected according to the expected noise level and disturbance intensity and kept fixed throughout all experiments. The maximum number of iterations was set to 6, and the convergence threshold was set to $10^{-2}$. In practice, convergence was typically achieved within 2--3 iterations with a convergence threshold of $10^{-2}$, while no more than 6 iterations were required in all tested scenarios. All filters were evaluated using a fixed set of parameters selected according to the IMU noise characteristics for both static and dynamic experiments to ensure a fair comparison.

\subsection{Static Experiments}

\subsubsection{Dynamic magnetic interference experiment}
To evaluate the robustness of the proposed algorithms under strong time-varying magnetic disturbances, a dynamic magnetic interference experiment was conducted under static conditions. The IMU was rigidly fixed and remained motionless throughout the experiment, while magnetic objects were deliberately moved in its vicinity to generate controlled, time-varying magnetic disturbances. This experimental design effectively isolates the impact of magnetic interference by eliminating the influence of motion-induced accelerations.

\begin{figure}[htbp]
\centering
\includegraphics[width=0.45\textwidth]{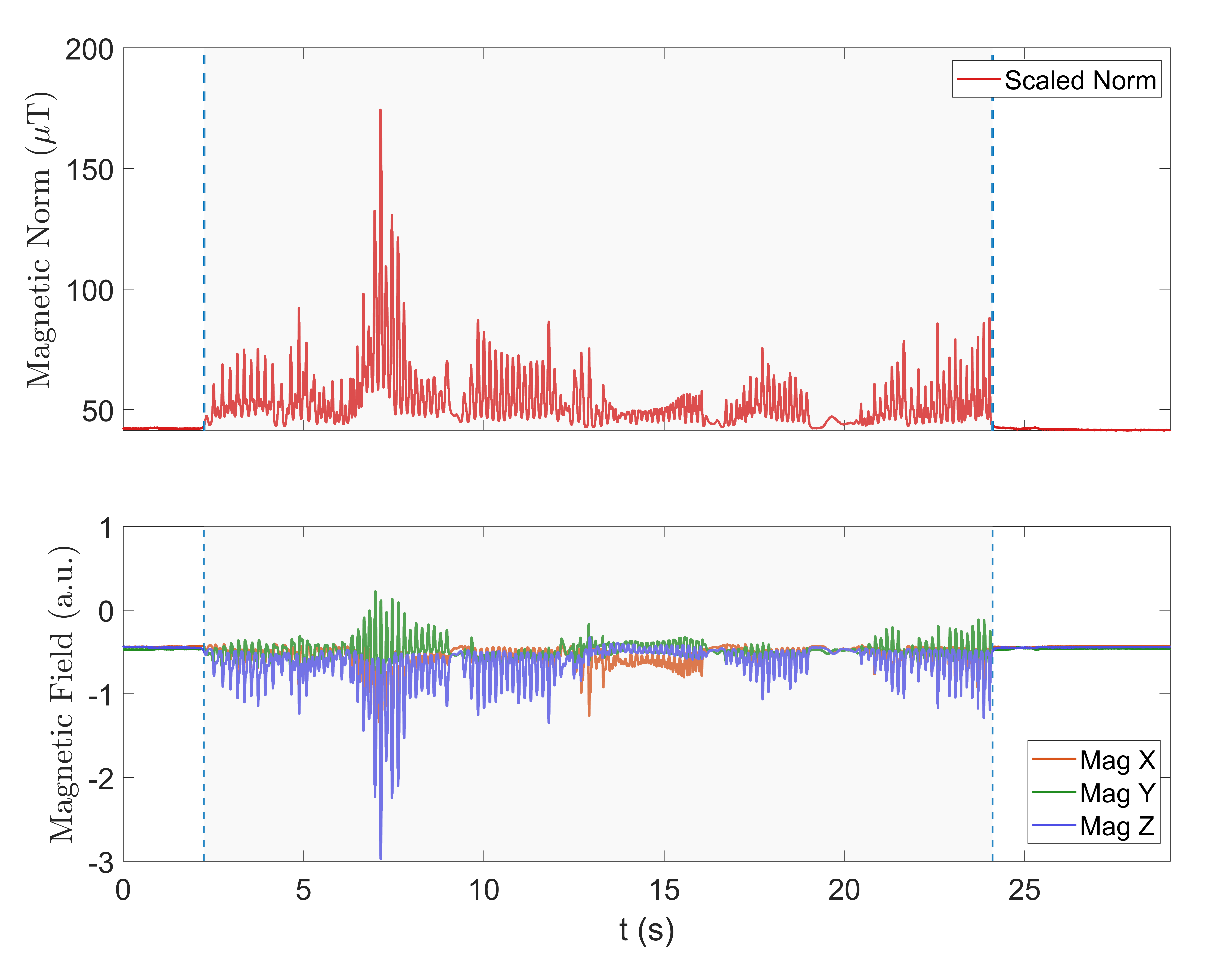}
\caption{Norm of the magnetometer measurements during the dynamic magnetic interference experiment.}
\label{fig:NormMag1}
\end{figure}

The $\ell_2$ norm of the triaxial magnetometer measurement is used as an indicator of magnetic disturbance level. Under nominal conditions, this norm is approximately constant and reflects the combined effect of the Earth's geomagnetic field and surrounding environmental disturbances. Figure~\ref{fig:NormMag1} presents representative data from the dynamic magnetic interference experiment: the upper panel shows the norm scaled to the nominal geomagnetic strength, and the lower panel shows the raw sensor-frame components. Outside the interval marked by the vertical dashed lines, the norm and all three axes are nearly stationary; within this interval, the norm departs sharply from its baseline with strong transient fluctuations, concurrent with large excursions in the triaxial signals, indicating severe magnetic interference.

\begin{figure}[htbp]
\centering
\includegraphics[width=0.45\textwidth]{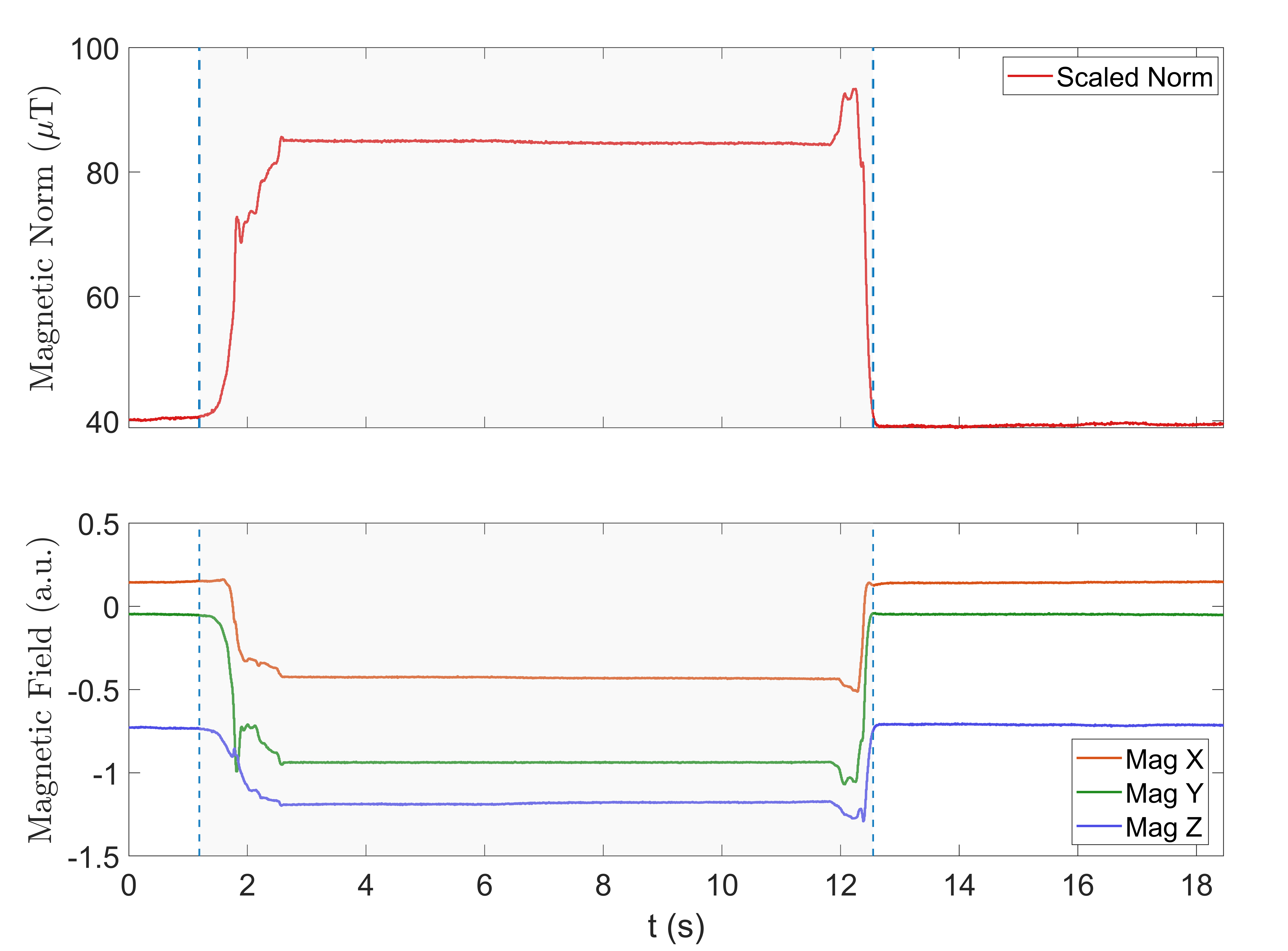}
\caption{Norm of the magnetometer measurements during the static magnetic bias experiment.}
\label{fig:NormMag2}
\end{figure}

\subsubsection{Static magnetic bias experiment}

This experiment was designed to evaluate the robustness of the algorithms against persistent magnetic bias. The IMU was placed flat and rigidly fixed in a stationary position, while a ferromagnetic object was positioned in close proximity to introduce a stable magnetic field distortion with an unknown direction. The magnetic disturbance was maintained for a certain period of time to simulate a sustained bias condition. This setup emulates common real-world scenarios, such as operation near steel structures or metallic furniture, where the geomagnetic field is consistently biased. After this period, the magnetic object was removed to investigate the recovery behavior of each algorithm once the magnetic disturbance was eliminated.

As illustrated in Fig.~\ref{fig:NormMag2}, the IMU was subjected to a sustained magnetic bias over a distinct time interval, which is manifested as a prolonged deviation of the magnetometer norm from its nominal value. The vertical axis in Fig.~\ref{fig:NormMag2} is defined in the same way as in Fig.~\ref{fig:NormMag1}. Such persistent magnetic distortions pose a significant challenge to orientation estimation algorithms that rely on the geomagnetic field for yaw correction, often leading to substantial heading errors.

\subsubsection{Results}
For the static experiments, the robustness of each algorithm is evaluated by computing the estimation errors between the estimated Euler angles and the ground truth. The quantitative results are summarized in Tables~\ref{tab:dynamic_noise} and~\ref{tab:static_bias}.  The proposed DMKCIEKF consistently outperforms the competing methods, achieving the lowest yaw estimation RMSE errors of $\textbf{0.165}^\circ$ and $\textbf{0.159}^\circ$ in Tables~\ref{tab:dynamic_noise} and~\ref{tab:static_bias}, respectively.
\begin{table}[htbp]
\centering
\caption{RMSE (maximum absolute error) of different algorithms under dynamic magnetic noise.}
\label{tab:dynamic_noise}
\small
\setlength{\tabcolsep}{4pt}
\begin{tabular}{cccc}
\hline
Algorithm & Yaw (deg) & Pitch (deg) & Roll (deg) \\ \hline
DMKCIEKF & 0.165 (1.132) & 0.391 (0.899) & 0.303 (0.760) \\
MKMC     & 0.207 (0.589) & 0.348 (0.752) & 0.643 (1.343) \\
EKF      & 4.421 (10.576) & 1.147 (2.516) & 7.558 (13.840) \\
IEKF     & 1.855 (2.994) & 0.972 (1.601) & 3.450 (5.458) \\
GD       & 4.347 (9.122) & 0.540 (1.929) & 0.705 (2.232) \\
ESKF     & 0.807 (1.581) & 4.354 (9.928) & 3.969 (8.668) \\
IGD      & 3.463 (4.562) & 0.272 (0.586) & 0.039 (0.324) \\
VQF      & 8.417 (11.592) & 0.177 (0.407) & 0.082 (0.218) \\
\hline
\end{tabular}
\end{table}

\begin{table}[htbp]
\centering
\caption{RMSE (maximum absolute error) of different algorithms under static magnetic bias.}
\label{tab:static_bias}
\small
\setlength{\tabcolsep}{4pt}
\begin{tabular}{cccc}
\hline
Algorithm & Yaw (deg) & Pitch (deg) & Roll (deg)\\ \hline
DMKCIEKF & 0.159 (1.446) & 0.520 (2.392) & 0.272 (0.694)\\
MKMC     & 0.548 (1.793) & 1.064 (2.623) & 0.303 (0.593)\\
EKF      & 23.303 (42.570) & 4.869 (7.746) & 18.895 (34.589) \\
IEKF     & 5.363 (9.036) & 1.327 (2.512) & 4.467 (7.346) \\
GD       & 25.719 (39.040) & 4.574 (9.693) & 1.121 (2.810) \\
ESKF     & 3.625 (8.411) & 8.821 (13.604) & 4.559 (7.304)\\
IGD      & 6.444 (10.277) & 0.310 (0.415) & 0.040 (0.087) \\
VQF      & 18.105 (25.385) & 0.120 (0.184) & 0.252 (0.328)\\
\hline
\end{tabular}
\end{table}

\begin{figure}[htbp]
\centering
\includegraphics[width=0.48\textwidth]{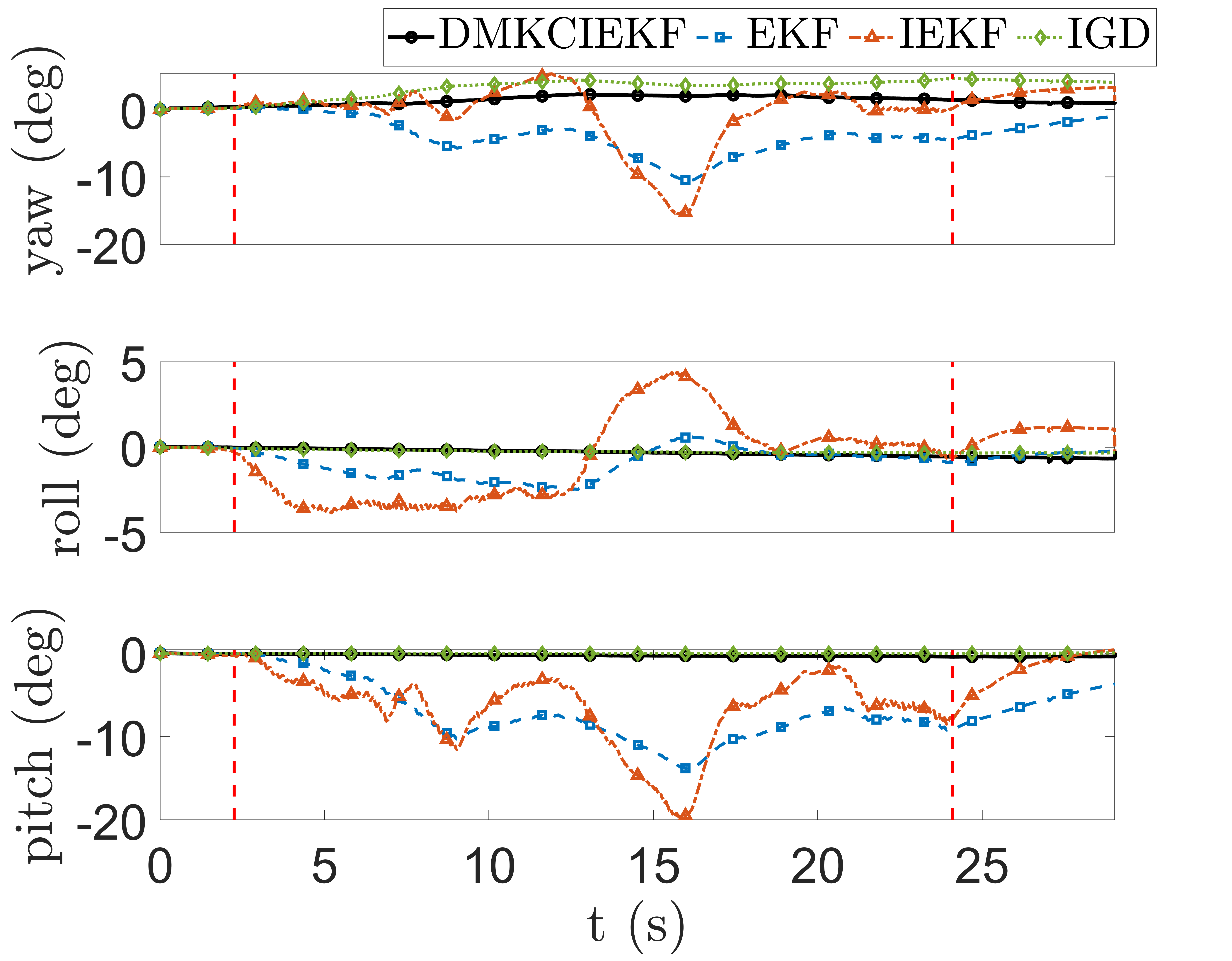}

    \caption{Euler angle errors of DMKCIEKF, EKF, IEKF, and IGD in dynamic magnetic interference experiment.}
    \label{fig:static_disturb_compare}
\end{figure}

\begin{figure}[htbp]
\centering
\includegraphics[width=0.48\textwidth]{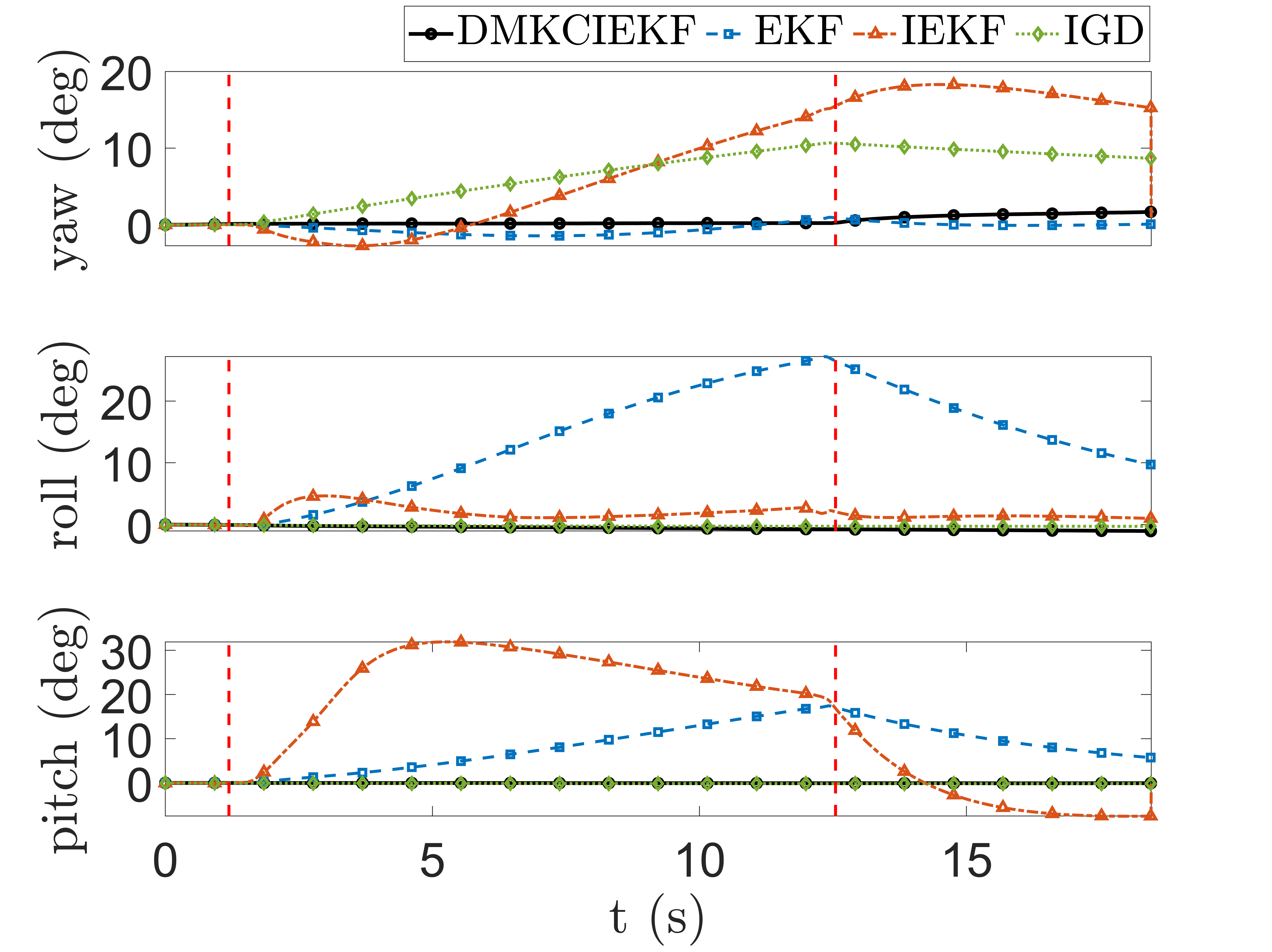}

    \caption{Euler angle errors of DMKCIEKF, EKF, IEKF, and IGD in static magnetic bias experiment.}
    \label{fig:static_stabledisturb_compare}
\end{figure}

Beyond the improved yaw accuracy, DMKCIEKF also preserves balanced roll and pitch performance under both dynamic magnetic disturbances and static magnetic bias. As shown in Tables~\ref{tab:dynamic_noise} and~\ref{tab:static_bias}, magnetic disturbances affect all three axes to varying degrees. However, the proposed method consistently achieves superior overall performance, with pitch and roll RMSEs remaining below $\mathbf{0.520}^\circ$ and $\mathbf{0.303}^\circ$, respectively.

In contrast, many existing methods exhibit satisfactory roll and pitch accuracy while suffering from significant degradation in yaw estimation.  This phenomenon can be explained by the fact that the geomagnetic vector, which typically points northward and slightly downward, is primarily used to correct yaw. Once the magnetic vector is distorted or biased, yaw estimation becomes the most severely affected channel.
Conventional Kalman-filter-based methods (EKF, IEKF, and ESKF) show noticeable performance degradation under magnetic disturbances, with increased errors across multiple axes. The large roll and pitch errors observed in EKF and IEKF under magnetic bias are mainly caused by the coupling between magnetometer measurements and attitude states in the nonlinear measurement model. Under persistent magnetic disturbances, corrupted magnetic measurements may introduce erroneous corrections not only in yaw but also in roll and pitch. In contrast, the proposed DMKCIEKF constrains the influence of magnetic disturbances primarily to the yaw channel, thereby effectively preventing the propagation of magnetic errors into roll and pitch estimation. Meanwhile, methods such as IGD and VQF maintain low roll and pitch errors but at the expense of severe yaw degradation, with yaw RMSEs exceeding $3^\circ$ in both scenarios.

Compared with MKMC, DMKCIEKF substantially reduces roll and pitch RMSEs under both dynamic magnetic noise and static magnetic bias conditions. Furthermore, Fig.~\ref{fig:static_disturb_compare} and Fig.~\ref{fig:static_stabledisturb_compare} further show that DMKCIEKF exhibits only minor perturbations in yaw and pitch angle. This indicates that the proposed decoupling strategy effectively suppresses the impact of magnetic disturbances on the heading and pitch channels, while limiting cross-axis error propagation and preserving attitude-estimation robustness.

% \begin{figure}[htbp]
% \centering
% \includegraphics[width=0.35\textwidth]{figure/Euler_static_stabledisturb.jpg}
% \caption{Estimation error of DMKCIEKF,MKMC,ESKF,EKF,IEKF,GD,IGD in static magnetic bias experiment}
% \label{fig:ErrorStaticexperiment2}
% \end{figure}

\subsection{Gait Estimation Experiments}
\subsubsection{Experiment description}
\begin{figure}[htbp]
\centering
\begin{subfigure}{0.8\linewidth}
    \centering
    \includegraphics[width=0.9\textwidth]{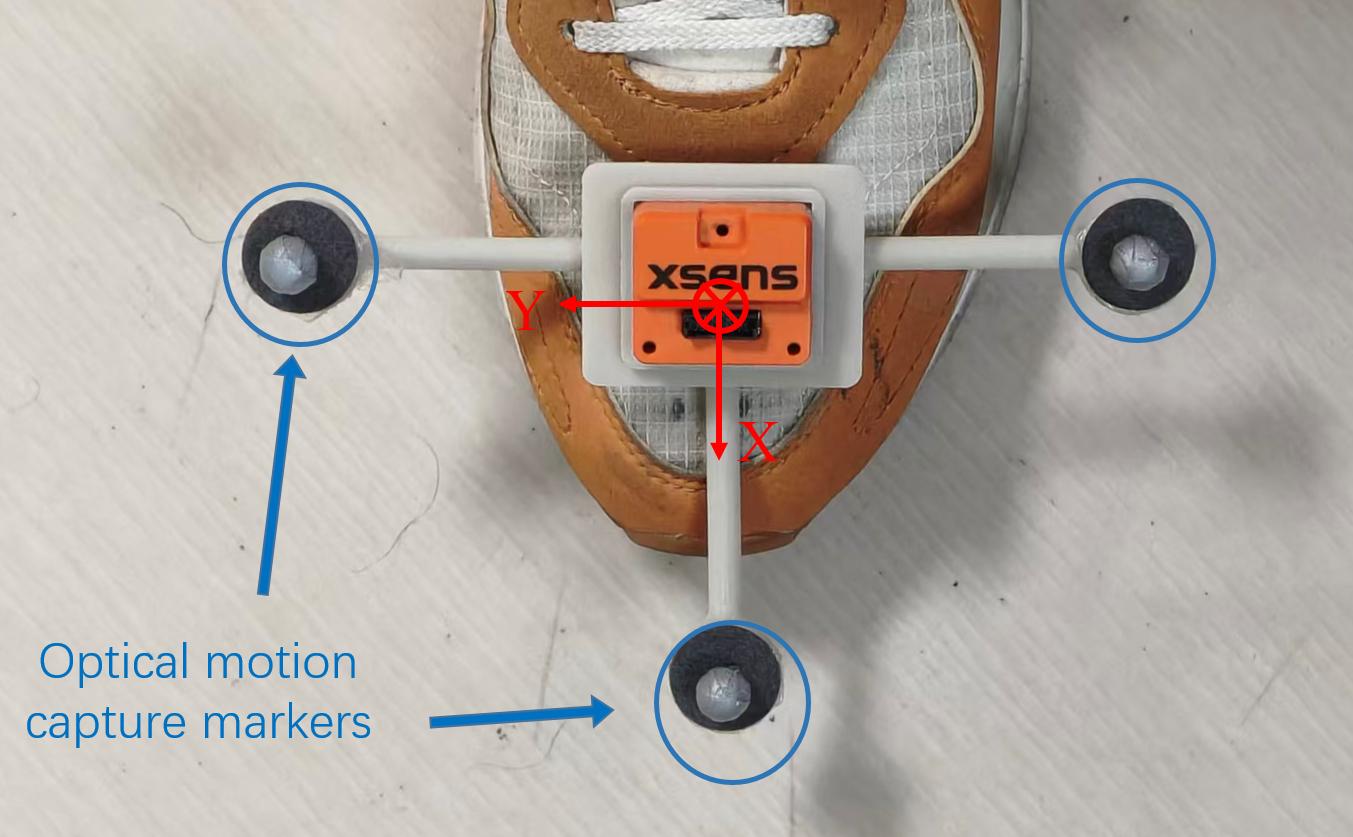}
    \caption{IMU fixation}
    \label{fig:IMU_tired}
\end{subfigure}
\begin{subfigure}{0.8\linewidth}
    \centering
    \includegraphics[width=0.9\textwidth]{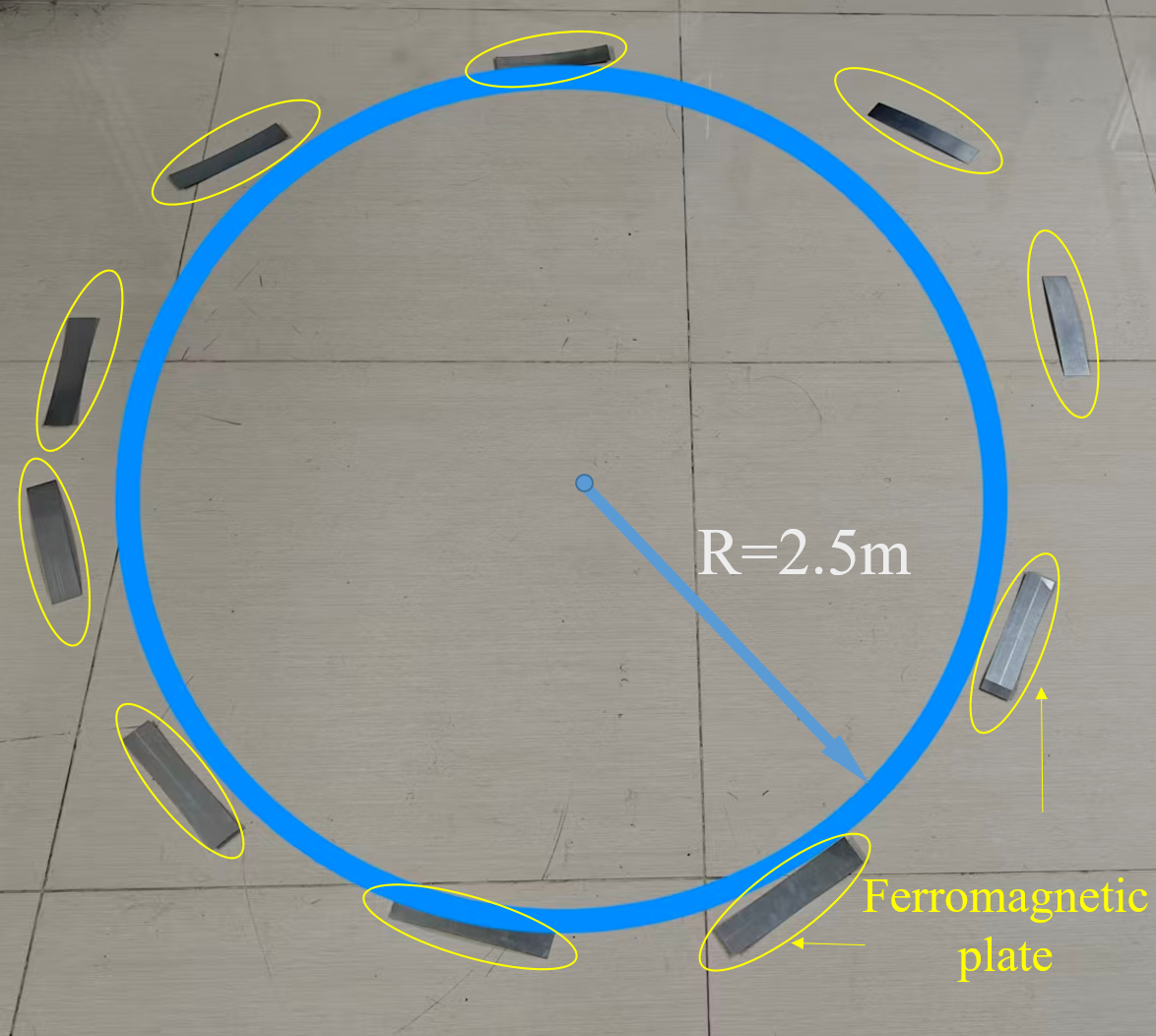}
    \caption{Experimental setup}
    \label{fig:walkCircle}
\end{subfigure}
\caption{(a) Illustration of IMU fixation and sensor frame on the foot; (b) experimental setup for the magnetic interference circle experiment.}
\end{figure}

This section presents comprehensive gait estimation experiments designed to evaluate the algorithm’s performance under different motion patterns, walking speeds, and environmental conditions. The IMU was mounted on the subject’s foot to capture foot motion data. An optical motion capture system was employed to provide high-accuracy ground-truth measurements for quantitative evaluation. 
As illustrated in Fig.~\ref{fig:IMU_tired}, the IMU was rigidly mounted on the foot using a dedicated fixture, with optical markers attached to ensure accurate reference measurements. The sensor coordinate frame is explicitly defined to maintain consistency between the IMU data and the reference system.

Three representative gait patterns were investigated:
\begin{itemize}
\item \textbf{Square Path}: walking along a $4\text{m} \times 4\text{m}$ rectangular trajectory;
\item \textbf{Circle Path}: walking along a circular trajectory with a radius of $2.5\text{m}$;
\item \textbf{Stairs}: consecutive stair ascent and descent motions.
\end{itemize}
Fig.~\ref{fig:walkCircle} illustrates the experimental setup for the circular walking experiment, where ferromagnetic plates were deliberately arranged along the trajectory to introduce localized magnetic disturbances.

Specifically, the Square and Circle paths were performed at two walking paces, namely \textbf{Fast} and \textbf{Slow}, corresponding to average walking speeds of approximately 1.5~m/s and 1.0~m/s, respectively. The Stairs pattern was conducted at a natural pace. In addition, each speed condition was evaluated under two environmental settings:

\begin{itemize}
\item \textbf{Accelerometer Disturbance}: the environment includes sources of acceleration-induced disturbances (e.g., bumps or vibrations) that affect the accelerometer measurements, while the magnetic field remains undisturbed, providing a baseline for testing robustness against dynamic motion.
\item \textbf{Both Disturbances}: the environment combines acceleration-induced disturbances with localized magnetic distortions introduced by ferromagnetic plates along the walking trajectory, affecting both the accelerometer and magnetometer measurements.
\end{itemize}

\begin{table}[h!]
\centering
\caption{Index of Gait Experiment Scenarios.}
\label{tab:gait_experiment_index}
\small
\begin{tabular}{@{}clll@{}}
\toprule
Index & Gait Pattern & Pace & Environment \\
\midrule
1 & Square & Fast & Accelerometer Disturbance \\
2 & Square & Fast & Both Disturbances \\
3 & Square & Slow & Accelerometer Disturbance \\
4 & Square & Slow & Both Disturbances \\
5 & Circle & Fast & Accelerometer Disturbance \\
6 & Circle & Fast & Both Disturbances \\
7 & Circle & Slow & Accelerometer Disturbance \\
8 & Circle & Slow & Both Disturbances \\
9 & Stairs & Natural & Accelerometer Disturbance \\
10 & Stairs & Natural & Both Disturbances \\
\bottomrule
\end{tabular}
\end{table}

\begin{table*}[h!]
\centering
\caption{RMSE (maximum absolute error) of Euler angles for different gait scenarios and algorithms.}
\label{tab:gait_results}
\scriptsize
\begin{tabular}{@{}cccccccccc@{}}
\toprule
Index & Angles (deg) & DMKCIEKF & MKMC & EKF & IEKF & GD & ESKF & IGD & VQF \\
\midrule
\multirow{3}{*}{1}
  & Yaw & \textbf{0.423~(4.382)} & 0.492~(4.095) & 7.494~(22.921) & 7.019~(19.844) & 10.257~(34.380) & 5.706~(40.571) & 17.090~(25.537) & 1.021~(5.944) \\
  & Roll & \textbf{0.647~(6.225)} & 0.727~(6.750) & 2.541~(8.107) & 2.618~(9.416) & 3.928~(8.880) & 7.054~(15.366) & 1.318~(6.777) & 3.098~(16.504) \\
  & Pitch & \textbf{0.705~(8.339)} & 0.722~(8.440) & 3.155~(13.536) & 3.026~(12.806) & 5.263~(23.268) & 8.834~(37.975) & 1.207~(7.379) & 1.981~(8.724) \\
\midrule
\multirow{3}{*}{2}
  & Yaw & \textbf{0.450 (2.423)} & 0.603 (3.841) & 1.605 (4.739) & 2.443 (6.037) & 4.564 (11.214) & 5.903 (19.727) & 8.042 (13.382) & 9.462 (25.205) \\
  & Roll & \textbf{0.686 (3.172)} & 0.904 (4.342) & 4.799 (9.464) & 5.474 (10.595) & 8.841 (15.302) & 13.737 (21.364) & 6.201 (10.473) & 23.159 (33.708) \\
  & Pitch & \textbf{0.595 (3.441)} & 0.751 (4.852) & 3.224 (9.787) & 6.654 (18.742) & 9.153 (21.960) & 9.559 (23.091) & 6.840 (15.909) & 26.645 (42.084) \\
\midrule
\multirow{3}{*}{3}
  & Yaw & \textbf{0.295 (1.725)} & 0.377 (2.165) & 8.427 (18.116) & 6.303 (14.339) & 15.522 (25.434) & 8.688 (17.360) & 25.657 (33.188) & 0.417 (2.260) \\
  & Roll & \textbf{0.512 (3.410)} & 0.640 (3.025) & 3.296 (7.859) & 3.119 (7.874) & 4.753 (12.898) & 9.394 (18.415) & 1.008 (4.667) & 2.420 (13.749) \\
  & Pitch & \textbf{0.332 (2.104)} & 0.438 (2.927) & 3.233 (9.357) & 3.711 (8.121) & 6.169 (13.275) & 10.797 (22.105) & 0.755 (3.716) & 0.901 (4.690) \\
\midrule
\multirow{3}{*}{4}
  & Yaw & \textbf{0.341 (1.608)} & 0.439 (2.081) & 3.056 (6.943) & 2.829 (6.294) & 10.702 (18.228) & 7.961 (17.856) & 14.225 (19.591) & 45.272 (59.559) \\
  & Roll & \textbf{0.479 (4.104)} & 0.620 (4.055) & 4.250 (9.179) & 4.620 (9.982) & 5.158 (10.194) & 9.408 (19.561) & 1.785 (5.630) & 3.428 (11.551) \\
  & Pitch & \textbf{0.360 (2.418)} & 0.425 (2.554) & 3.458 (7.804) & 4.119 (9.012) & 6.433 (11.822) & 11.313 (20.614) & 1.634 (3.997) & 3.072 (8.248) \\
\midrule
\multirow{3}{*}{5}
  & Yaw & \textbf{0.306 (0.931)} & 0.411 (1.567) & 4.438 (11.225) & 2.623 (7.112) & 6.911 (14.508) & 4.392 (12.164) & 14.692 (23.634) & 0.945 (2.719) \\
  & Roll & \textbf{0.481 (2.215)} & 0.594 (2.902) & 3.016 (8.812) & 2.283 (6.621) & 4.007 (8.195) & 6.013 (11.688) & 0.730 (2.438) & 2.191 (7.699) \\
  & Pitch & \textbf{0.326 (1.354)} & 0.382 (1.819) & 2.069 (5.657) & 2.021 (5.874) & 4.361 (10.194) & 6.549 (15.000) & 0.683 (2.551) & 1.638 (6.559) \\
\midrule
\multirow{3}{*}{6}
  & Yaw & \textbf{0.599 (2.612)} & 0.813 (3.467) & 3.863 (8.442) & 2.627 (5.548) & 5.727 (10.549) & 4.231 (10.944) & 10.079 (16.972) & 0.837 (3.255) \\
  & Roll & \textbf{0.709 (3.799)} & 0.929 (4.416) & 2.684 (7.963) & 2.203 (5.655) & 3.941 (8.372) & 6.438 (13.033) & 0.730 (3.555) & 1.840 (6.417) \\
  & Pitch & \textbf{0.607 (3.460)} & 0.846 (4.907) & 2.676 (8.486) & 2.199 (6.334) & 3.919 (9.404) & 7.078 (14.418) & 0.670 (4.283) & 1.496 (6.359) \\
\midrule
\multirow{3}{*}{7}
  & Yaw & \textbf{0.337 (1.470)} & 0.422 (1.653) & 1.457 (4.228) & 0.654 (2.347) & 5.305 (11.271) & 3.789 (11.412) & 5.758 (11.901) & 0.551 (1.906) \\
  & Roll & \textbf{0.582 (3.300)} & 0.660 (3.386) & 2.030 (5.762) & 0.882 (3.167) & 4.482 (9.907) & 4.634 (13.403) & 0.590 (3.180) & 1.936 (7.502) \\
  & Pitch & \textbf{0.307 (1.550)} & 0.409 (2.204) & 1.986 (5.266) & 1.256 (3.147) & 3.961 (8.992) & 7.193 (14.127) & 0.661 (2.212) & 2.189 (7.607) \\
\midrule
\multirow{3}{*}{8}
  & Yaw & \textbf{0.149 (0.572)} & 0.259 (1.071) & 0.413 (1.202) & 0.295 (0.944) & 1.260 (3.273) & 0.445 (1.651) & 6.446 (12.302) & 2.213 (4.486) \\
  & Roll & \textbf{0.373 (1.336)} & 0.438 (1.451) & 0.668 (1.834) & 0.707 (2.117) & 1.683 (3.362) & 0.801 (1.584) & 0.601 (1.693) & 6.175 (14.664) \\
  & Pitch & \textbf{0.229 (0.939)} & 0.355 (1.836) & 0.566 (1.571) & 0.759 (1.664) & 3.509 (6.165) & 2.967 (5.597) & 0.413 (1.300) & 4.863 (11.969) \\
\midrule
\multirow{3}{*}{9}
  & Yaw & \textbf{0.455 (1.763)} & 0.584 (1.878) & 1.409 (3.215) & 0.884 (2.403) & 2.672 (5.222) & 2.247 (4.270) & 3.272 (4.949) & 1.108 (3.008) \\
  & Roll & \textbf{0.710 (2.374)} & 0.722 (2.178) & 1.468 (3.637) & 0.806 (2.295) & 1.164 (3.063) & 1.273 (3.523) & 1.048 (2.820) & 0.834 (2.562) \\
  & Pitch & \textbf{0.408 (1.636)} & 0.597 (2.111) & 1.160 (2.680) & 1.122 (2.999) & 2.041 (4.117) & 2.657 (4.367) & 0.649 (2.304) & 0.598 (2.351) \\
\midrule
\multirow{3}{*}{10}
  & Yaw & \textbf{0.307 (1.671)} & 0.361 (1.619) & 2.542 (4.354) & 1.094 (2.729) & 5.880 (8.305) & 4.552 (6.732) & 8.419 (10.228) & 5.380 (8.028) \\
  & Roll & \textbf{0.532 (3.209)} & 0.678 (3.176) & 0.950 (3.566) & 1.013 (3.162) & 2.647 (4.910) & 7.477 (10.049) & 0.538 (3.022) & 0.542 (3.194) \\
  & Pitch & \textbf{0.506 (1.937)} & 0.564 (2.063) & 1.319 (3.530) & 0.977 (2.745) & 4.178 (6.339) & 4.447 (7.227) & 0.690 (2.181) & 0.574 (2.102) \\
\bottomrule
\end{tabular}
\end{table*}

Fig. \ref{fig:IMU_tired} illustrates the placement and the sensor frame of the IMU on the foot. Fig. \ref{fig:walkCircle} shows the laboratory setup with magnetic interference sources arranged along a predefined circular trajectory. A similar configuration with a square trajectory was also implemented in the corresponding experiments.

\subsubsection{Results}

This combination of conditions yields ten distinct experimental scenarios, each indexed as shown in Table~\ref{tab:gait_experiment_index}. Each scenario was repeated at least three times. The quantitative RMSE results of yaw, roll, and pitch estimation are summarized in Table~\ref{tab:gait_results}.

In magnetically clean environments, DMKCIEKF achieves the lowest estimation errors among all compared methods, demonstrating high accuracy and stability under diverse gait motions. Under magnetic interference, although yaw errors increase for all algorithms, DMKCIEKF exhibits substantially smaller error growth than EKF, IEKF, GD, and IGD, indicating superior robustness. Moreover, the roll and pitch errors of DMKCIEKF remain consistently low across all scenarios, confirming effective suppression of magnetic contamination in inclination estimation. Compared with MKMC and VQF, DMKCIEKF provides more balanced performance across all three Euler angles.

\begin{figure}[htbp]
\centering
\includegraphics[width=0.5\textwidth]{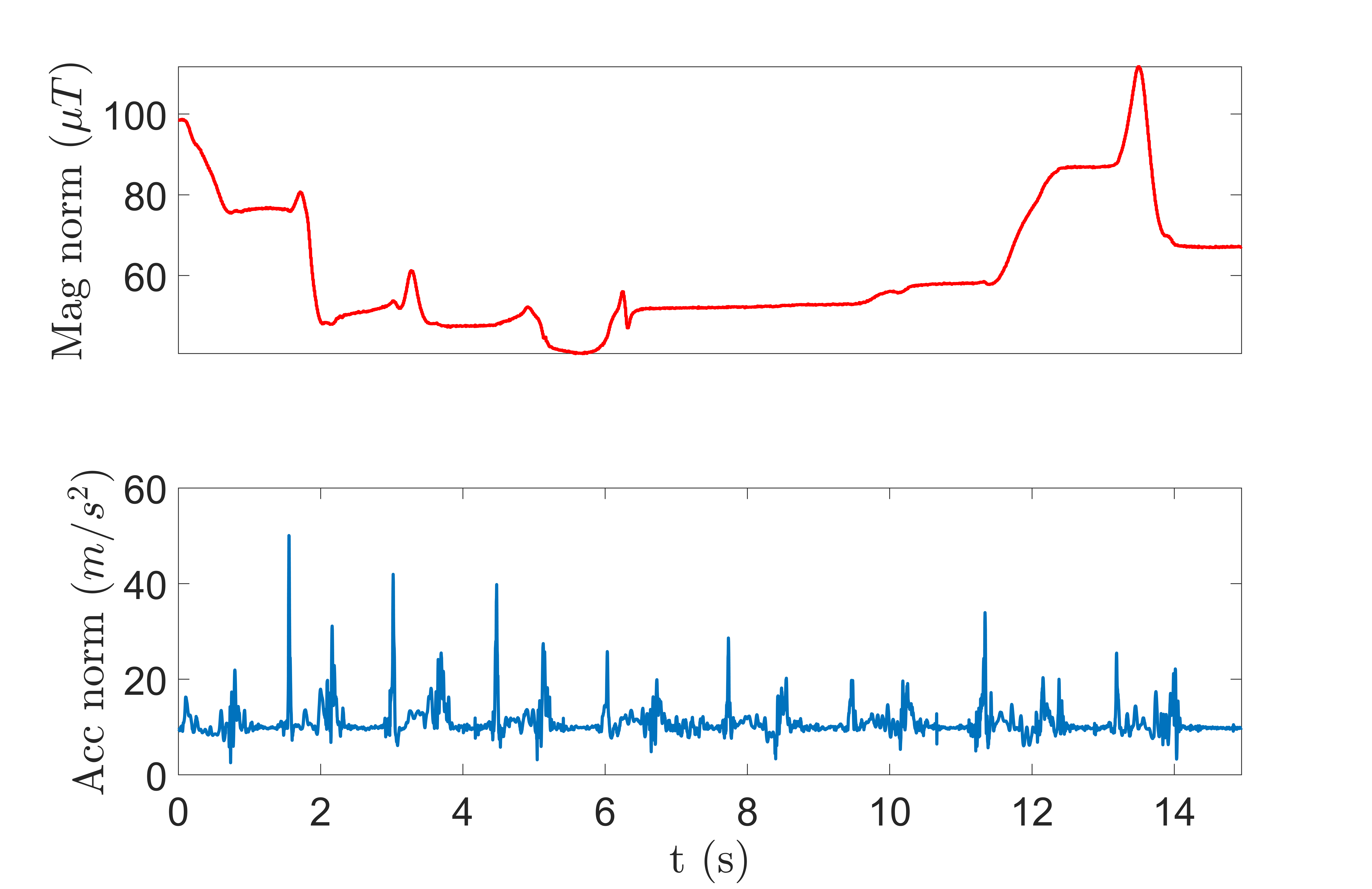}
\caption{Norms of the accelerometer and magnetometer readings in the square slow-walking experiment with magnetic interference.}
\label{fig:NormSquare}
\end{figure}

\begin{figure}[htbp]
\centering
\includegraphics[width=0.45\textwidth]{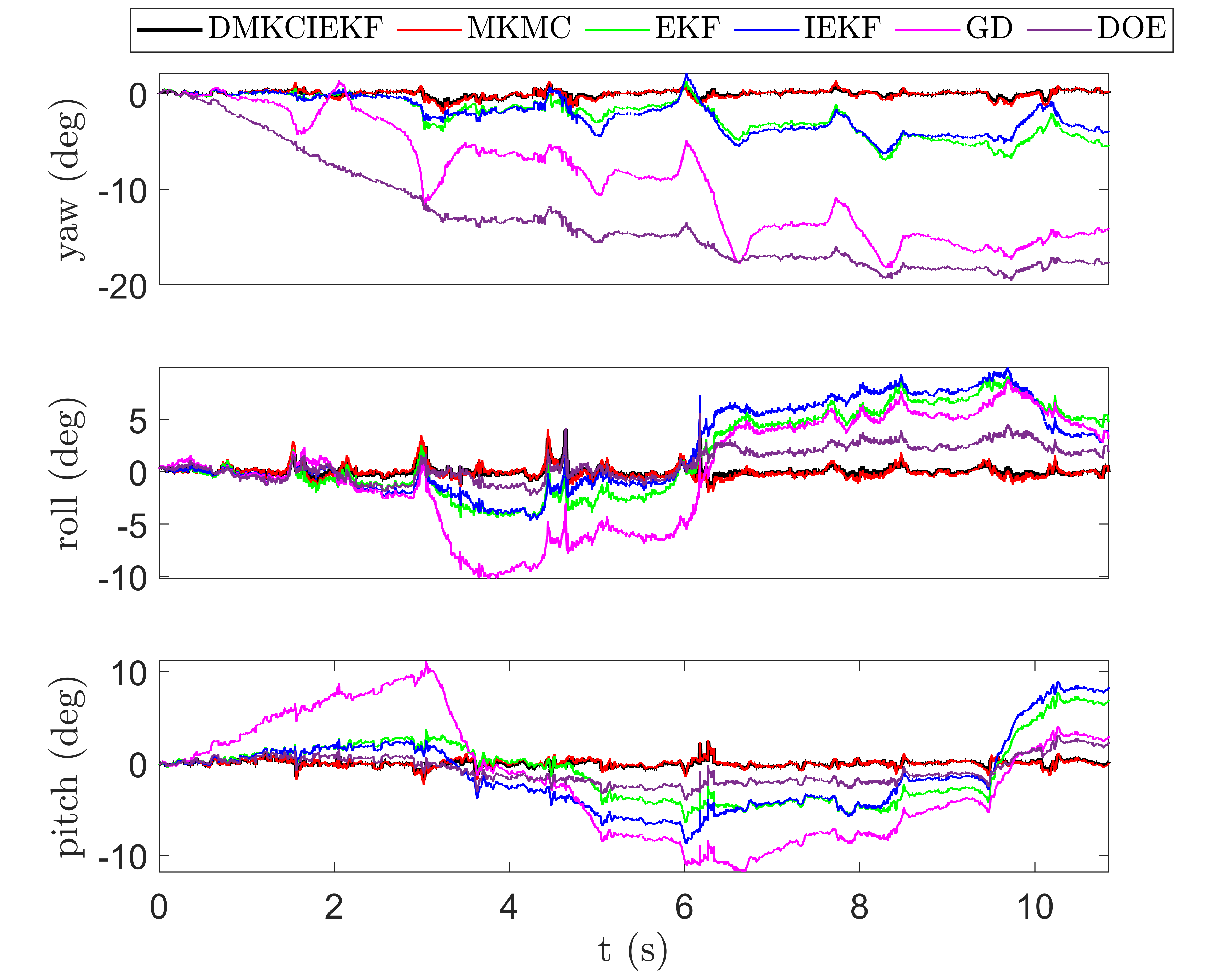}
\caption{Euler angle errors of DMKCIEKF, MKMC, EKF, IEKF, GD, and IGD in Experiment~4.}
\label{fig:ErrorSquare}
\end{figure}

The accelerometer and magnetometer measurements in the square magnetic-disturbed experiment are visualized in Fig.~\ref{fig:NormSquare}, showing that both sensors are severely affected by acceleration-induced and magnetic disturbances. Despite these interferences, DMKCIEKF provides stable and accurate Euler angle estimates (Fig.~\ref{fig:ErrorSquare}), achieving improved yaw accuracy while fully preserving roll and pitch performance. Compared with MKMC, DMKCIEKF consistently yields superior results, indicating that the proposed multi-kernel correntropy-based decoupling mechanism effectively suppresses sensor interference under highly disturbed gait conditions.

Overall, the proposed method consistently achieved accurate and stable orientation estimation across all tested scenarios. The results demonstrate that the proposed approach effectively mitigates the influence of magnetic disturbances while maintaining robust performance under both static and dynamic conditions.

\section{DISCUSSION}

The proposed decoupling strategy relies on the accelerometer and gyroscope measurements to estimate the gravity direction, which is subsequently used to define the horizontal plane for magnetometer decoupling.

Benefiting from the multi-kernel correntropy mechanism, the proposed method is able to effectively suppress transient non-gravitational accelerations. As a result, the estimated horizontal plane remains sufficiently accurate, enabling reliable decoupling of magnetometer measurements and preserving overall attitude estimation performance under short-duration disturbances.

However, in the presence of sustained non-gravitational accelerations or long-term sensor biases, the estimated gravity direction may become biased. Consequently, the robustness of the proposed method may degrade under prolonged extreme dynamic conditions.

Future work will focus on mitigating this limitation through adaptive gravity estimation and motion-aware weighting strategies. Additionally, incorporating complementary sensing modalities may further enhance robustness under highly dynamic conditions.

\section{CONCLUSION}

In this paper, we present the DMKCIEKF for robust orientation estimation in magnetically challenging environments. The proposed method demonstrates strong resistance to both accelerative and magnetic disturbances by integrating a multi-kernel correntropy-based filtering mechanism. The correntropy criterion effectively suppresses disturbances in accelerometer and magnetometer measurements, while the decoupled update significantly reduces the influence of magnetic interference on roll and pitch estimation. 

Extensive experimental validation across multiple gait scenarios, including static tests with dynamic acceleration noise and stable magnetic bias, as well as dynamic evaluations across ten distinct gait scenarios, confirms the robustness and accuracy of the proposed algorithm. Comparative results reveal that DMKCIEKF achieves significant improvements over conventional approaches (EKF, IEKF, GD, and ESKF), while maintaining a competitive advantage over state-of-the-art methods (VQF, MKMC, and IGD), particularly in magnetically corrupted environments. The method exhibits exceptional precision, with yaw RMSE remaining below $0.4912^\circ$ and roll/pitch errors under $0.7094^\circ$, even under severe magnetic interference conditions. 
Compared with existing methods, the advantages of the proposed approach become more evident under severe magnetic disturbances and dynamic gait scenarios. The decoupled measurement model prevents magnetic disturbances from contaminating roll and pitch estimation, while the multi-kernel correntropy framework enhances robustness against non-Gaussian measurement errors.

	\bibliographystyle{IEEEtran}

	\bibliography{reference}

	\begin{IEEEbiography}[{\includegraphics[width=1in,height=1.25in,clip,keepaspectratio]{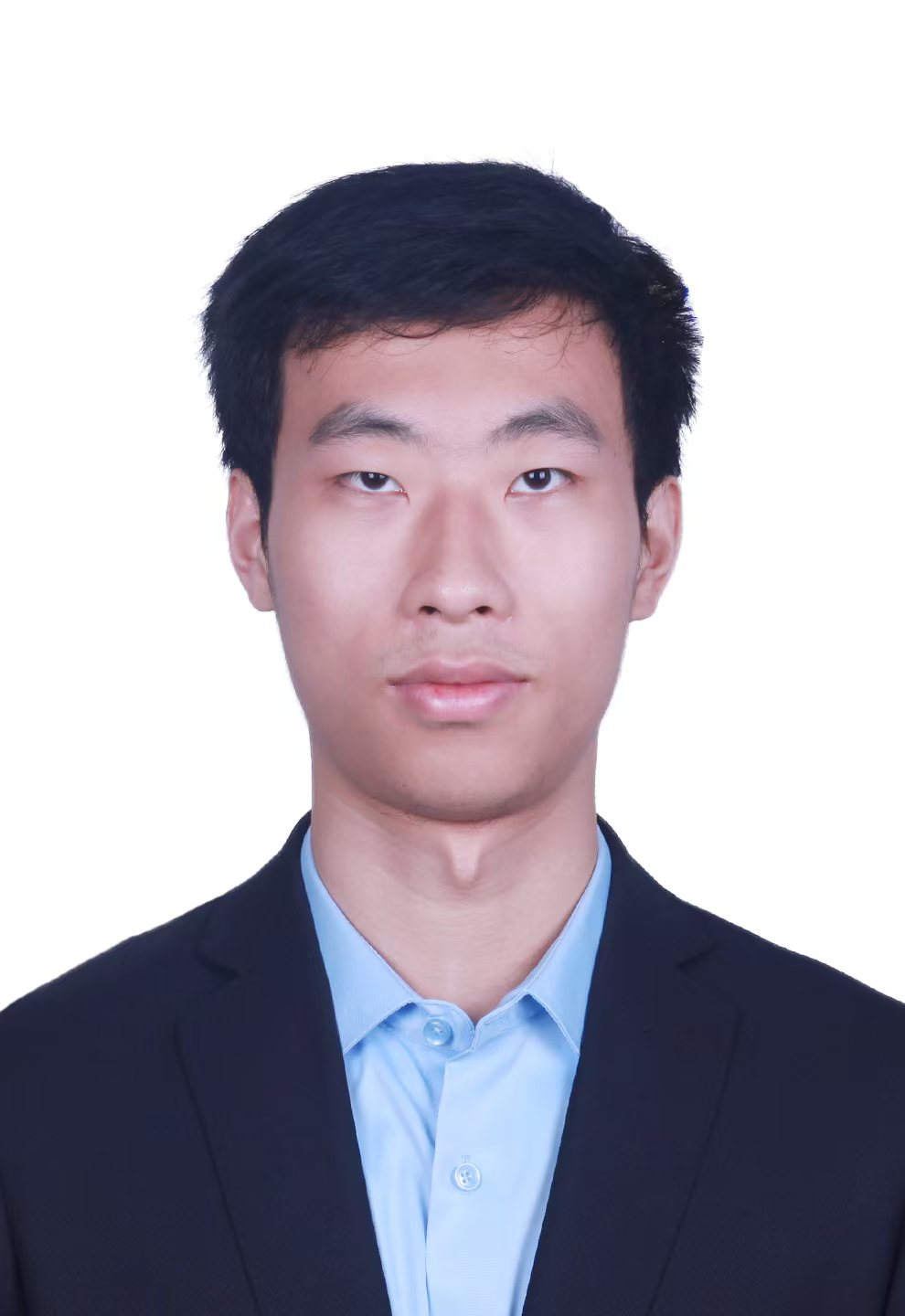}}]
	{Yichen Liang} received the B.E. degree from Beijing Institute of Technology, Beijing, China, in 2025. He is currently working toward the M.S. degree with the School of Automation, Beijing Institute of Technology, Beijing, China. His research interests include Kalman filtering, state estimation, and exoskeletons.
\end{IEEEbiography}

	\begin{IEEEbiography}[{\includegraphics[width=1in,height=1.25in,clip,keepaspectratio]{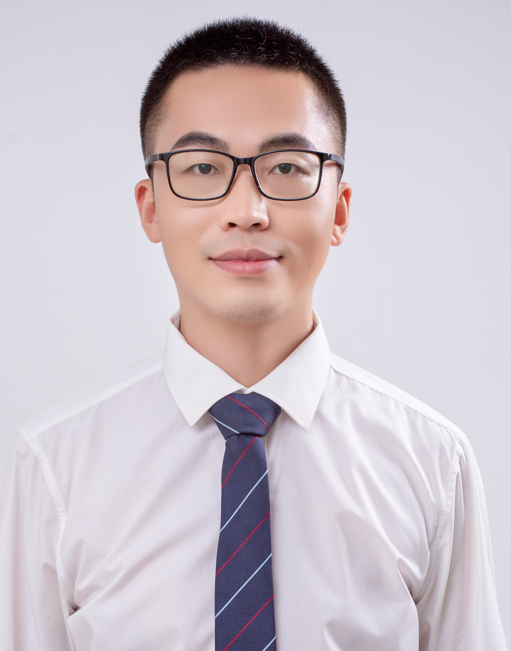}}]
	{Shilei Li} received the B.E. degree in Detection Guidance and Control Technology and M.S. degree in Control Engineering both from Harbin Institute of Technology, Harbin, China, in 2015 and 2018 respectively, and the Ph.D. degree in Electronic and Computer Engineering from The Hong Kong University of Science and Technology, Hong Kong, China, in 2022. Currently, he is an assistant professor at the School of Automation, Beijing Institute of Technology, China. His research interests include robust Kalman filtering, orientation estimation of IMUs, synchronization control, human-robot interaction, and exoskeletons.
\end{IEEEbiography}

\begin{IEEEbiography}[{\includegraphics[width=1in,height=1.25in,clip,keepaspectratio]{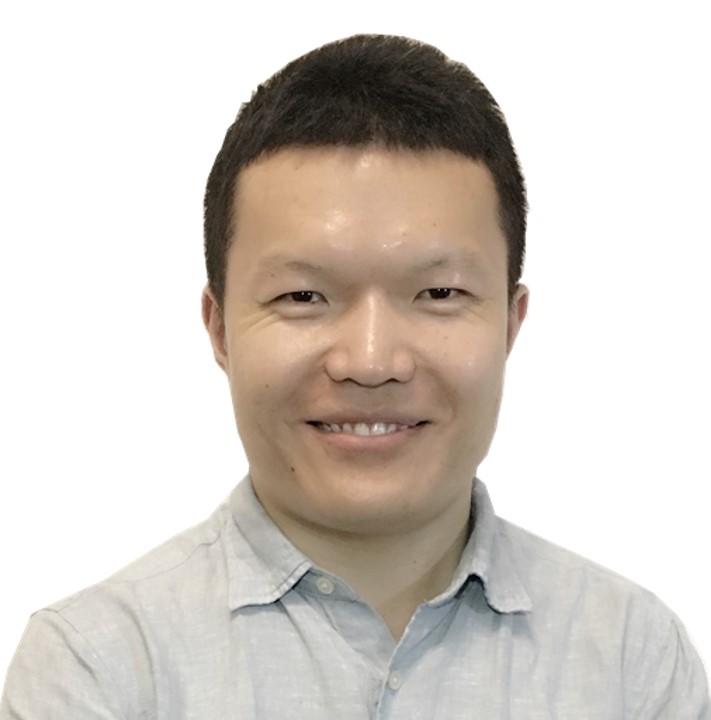}}]
	{Lisheng Kuang}is now a postdoctoral researcher at Scuola Superiore Sant'Anna, Pisa.
He received the Ph.D. degree from CNRS-IRISA, Rennes,
France and University of Rennes, in 2023. He had five months visiting the Extended Reality
and Robotics (xR2) Lab, Aarhus University, Aarhus,
Denmark, in 2022. He was a research Associate with the Italian
Institute of Technology, Genova, Italy, in 2019. He is an Associate Editor of IEEE Robotics and Automation Letters, a member of Young Editor board of SmartBot. His research interests include the
design, prototyping, testing, and control of wearable
robots for applications in human mobility aids and rehabilitation.
\end{IEEEbiography}

\begin{IEEEbiography}[{\includegraphics[width=1in,height=1.25in,clip,keepaspectratio]{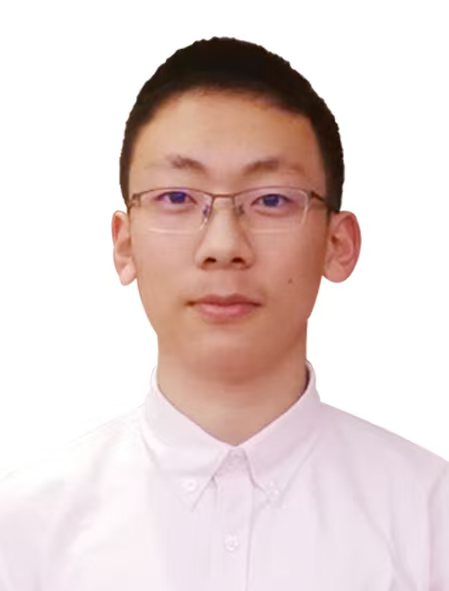}}]
	{Chongyi Zhong} is currently working towards the B.S. degree in Mathematics and Applied Mathematics at the School of Mathematics and Statistics, Beijing Institute of Technology, Beijing, China. His research interests include Kalman filtering, state estimation, and Lie group.
\end{IEEEbiography}

\begin{IEEEbiography}[{\includegraphics[width=1in,height=1.25in,clip,keepaspectratio]{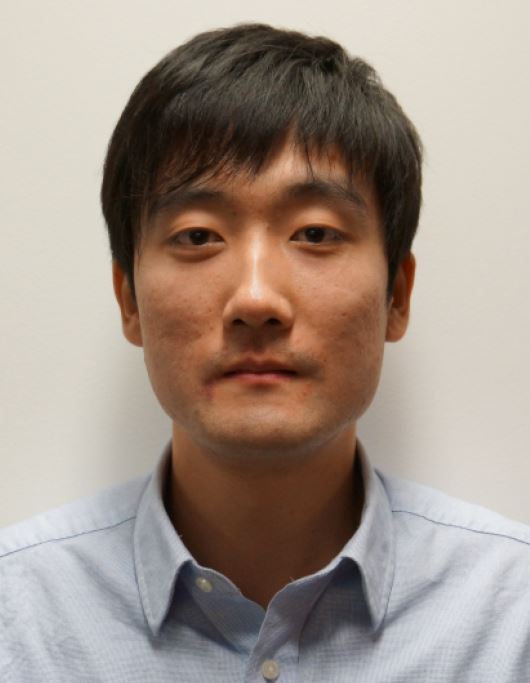}}]
	{Dawei Shi}  received the B.E. degree in Electrical Engineering and Automation from the Beijing Institute of Technology, Beijing, China,
	in 2008, the Ph.D. degree in Control Systems from the University of Alberta, Edmonton, AB, Canada, in 2014. In December 2014, he was appointed as an Associate Professor at the School of Automation, Beijing Institute of Technology. From February 2017 to July 2018, he was with
	the Harvard John A. Paulson School of Engineering and Applied Sciences, Harvard University, as a Postdoctoral Fellow in bioengineering. Since July 2018, he has been with the School of Automation, Beijing Institute of Technology, where he is a professor. His research focuses on the analysis and synthesis of complex sampled-data control systems with applications to biomedical engineering, robotics, and motion systems. He serves as an Associate Editor/Technical Editor for IEEE Transactions on Industrial Electronics, IEEE/ASME Transactions on Mechatronics, IEEE Control Systems Letters, and IET Control Theory and Applications. He is a member of the Early Career Advisory Board of Control Engineering Practice. He was a Guest Editor for European Journal of Control. He served as an associate editor for IFAC World Congress and is a member of the IEEE Control Systems Society Conference Editorial Board. He is a Senior Member of the IEEE.
\end{IEEEbiography}

\begin{IEEEbiography}[{\includegraphics[width=1in,height=1.25in,clip,keepaspectratio]{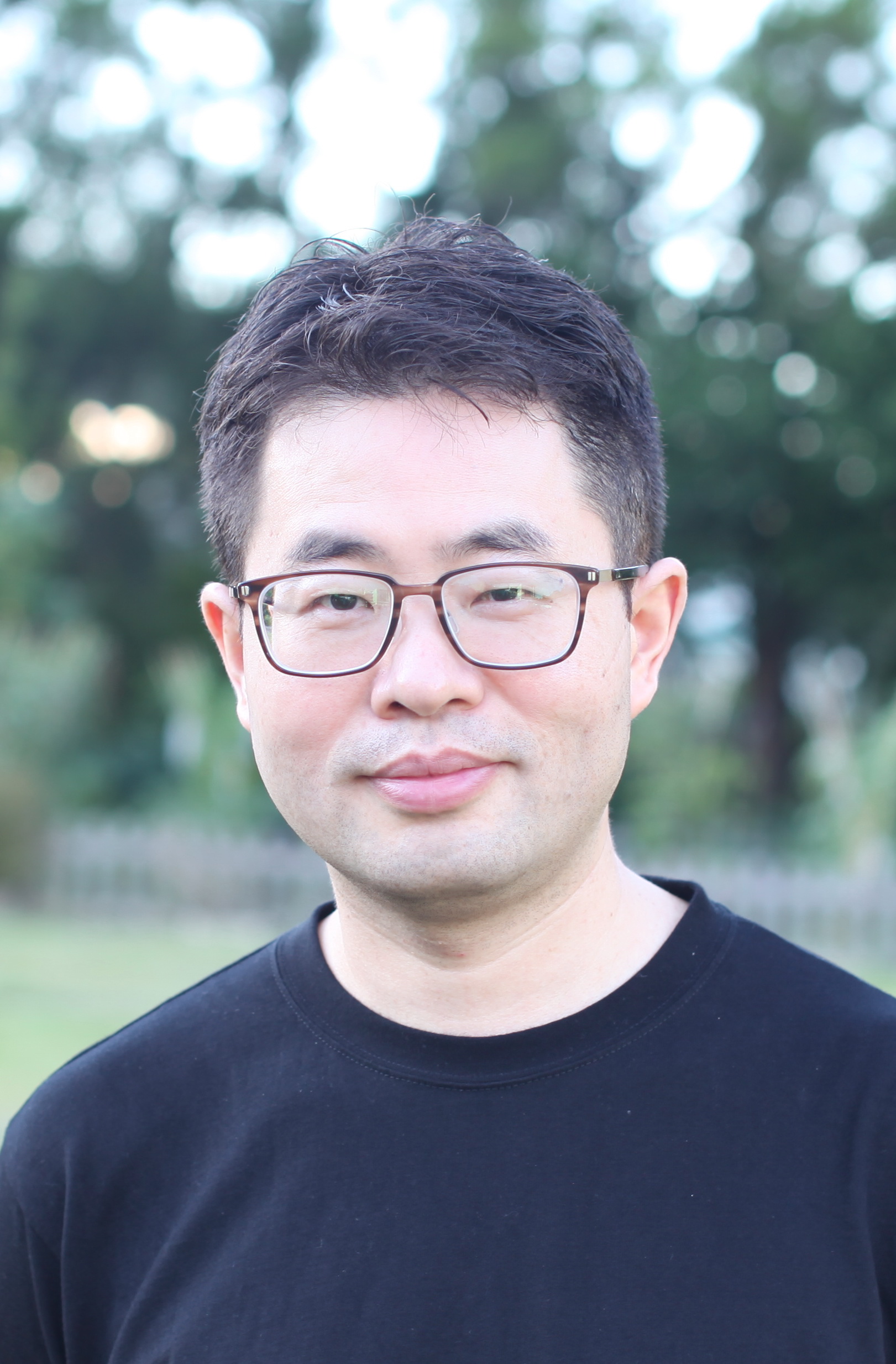}}]
	{Ling Shi}(Fellow, IEEE) received the B.S. degree in electrical and electronic engineering from Hong Kong University of Science and Technology, Kowloon, Hong Kong, in 2002 and the Ph.D. degree in Control and Dynamical Systems from California Institute of Technology, Pasadena, CA, USA, in 2008. He is currently a Professor in the Department of Electronic and Computer Engineering, and the associate director of the Robotics Institute, both at the Hong Kong University of Science and Technology. His research interests include cyber-physical systems security, networked control systems, sensor scheduling, event-based state estimation, and exoskeleton robots. He served as an editorial board member for the European Control Conference 2013-2016. He was a subject editor for International Journal of Robust and Nonlinear Control (2015-2017). He has been serving as an associate editor for IEEE Transactions on Control of Network Systems from July 2016, and an associate editor for IEEE Control Systems Letters from Feb 2017. He also served as an associate editor for a special issue on Secure Control of Cyber Physical Systems in the IEEE Transactions on Control of Network Systems in 2015-2017. He served as the General Chair of the 23rd International Symposium on Mathematical Theory of Networks and Systems (MTNS 2018). He is a member of the Young Scientists Class 2020 of the World Economic Forum (WEF) and he is a fellow of IEEE (Class 2023). 
\end{IEEEbiography}
	
\end{document}